\documentclass[letterpaper,twocolumn,10pt]{article}
\usepackage{style/usenix2019_v3}

\usepackage{graphicx}
\usepackage{amsmath}
\usepackage{amssymb} %
\usepackage{nicefrac} %
\usepackage{booktabs}
\usepackage{multirow} %
\usepackage{array}
\usepackage{xspace}
\usepackage{comment}
\usepackage{enumitem}
\usepackage[capitalise]{cleveref}
\usepackage{subcaption}
\usepackage[normalem]{ulem} %
\usepackage{algorithm}
\usepackage[noend]{algpseudocode} %
\crefname{algorithm}{Alg.}{Algs.} %
\Crefname{algorithm}{Alg.}{Algs.}
\usepackage{xurl} %
\usepackage[skins,breakable]{tcolorbox} %
\graphicspath{{figures/}}

\newcommand{\sys}{Rosace\xspace}

\newcommand{\nmodels}{eight\xspace}

\makeatletter
\newcommand{\mix}[1]{{\fontfamily{zi4}\fontsize{\strip@pt\dimexpr0.93\dimexpr\f@size pt\relax\relax}{\f@baselineskip}\selectfont #1}\xspace}
\makeatother

\newcommand{\val}[1]{\textcolor{black}{#1}}

\definecolor{insightrule}{HTML}{6F93C2}   %
\definecolor{insightbg}{HTML}{F5F8FC}     %
\definecolor{insightframe}{HTML}{DBE7F5}  %
\newtcolorbox{notebox}[3]{enhanced, breakable, frame hidden, boxrule=0pt, arc=0pt, outer arc=0pt,
  colback=#2, borderline west={3pt}{0pt}{#1},
  borderline north={0.6pt}{0pt}{#3}, borderline south={0.6pt}{0pt}{#3}, borderline east={0.6pt}{0pt}{#3},
  left=6pt, right=4pt, top=3pt, bottom=3pt, boxsep=0pt,
  before skip=4pt plus 1pt, after skip=0pt plus 1pt, parbox=false}
\newcommand{\insight}[2]{\begin{notebox}{insightrule}{insightbg}{insightframe}\noindent\textbf{Insight #1.} #2\end{notebox}}
\DeclareRobustCommand{\step}[1]{\tikz[baseline={([yshift=-0.35em]s.center)}]\node[circle,fill=black,text=white,inner sep=0pt,minimum size=1em,font=\sffamily\bfseries\upshape\footnotesize](s){#1};}
\crefname{section}{Sec.}{Secs.}
\Crefname{section}{Sec.}{Secs.}
\crefname{subsection}{Sec.}{Secs.}
\Crefname{subsection}{Sec.}{Secs.}
\crefname{subsubsection}{Sec.}{Secs.}
\Crefname{subsubsection}{Sec.}{Secs.}

\setlist[itemize]{leftmargin=*, topsep=2pt, itemsep=1pt, parsep=0pt}
\makeatletter
\renewcommand\section{\@startsection{section}{1}{\z@}{-2.4ex \@plus -.6ex \@minus -.2ex}{1.2ex \@plus .2ex}{\reset@font\large\bfseries}}
\renewcommand\subsection{\@startsection{subsection}{2}{\z@}{-2ex \@plus -.5ex \@minus -.2ex}{1ex \@plus .2ex}{\normalfont\large\bfseries}}
\renewcommand\subsubsection{\@startsection{subsubsection}{3}{\z@}{-1.6ex \@plus -.4ex \@minus -.2ex}{0.8ex \@plus .2ex}{\normalfont\normalsize\bfseries}}
\renewcommand\paragraph{\@startsection{paragraph}{4}{\z@}{1.2ex \@plus .4ex \@minus .2ex}{-1em}{\normalfont\normalsize\bfseries}}
\g@addto@macro\normalsize{%
  \setlength{\abovedisplayskip}{5pt plus 2pt minus 2pt}\setlength{\belowdisplayskip}{5pt plus 2pt minus 2pt}%
  \setlength{\abovedisplayshortskip}{2pt plus 2pt}\setlength{\belowdisplayshortskip}{4pt plus 2pt minus 2pt}}
\def\@maketitle{\newpage
  \vspace*{-0.12in}%
  \begin{center}%
    {\Large\bfseries \@title \par}%
    \vskip 0.15in
    \@author\par
  \end{center}%
  \vskip 0.13in}
\renewcommand\abstract{\begin{center}{\large\bfseries \abstractname}\end{center}\vspace{-0.9ex}}
\let\oldthebibliography\thebibliography   %
\renewcommand\thebibliography[1]{\oldthebibliography{#1}\setlength{\itemsep}{1pt plus 0.5pt}\setlength{\parsep}{0pt}}
\makeatother

\begin{document}

\date{}

\title{\raisebox{-0.22em}{\includegraphics[height=1.25em]{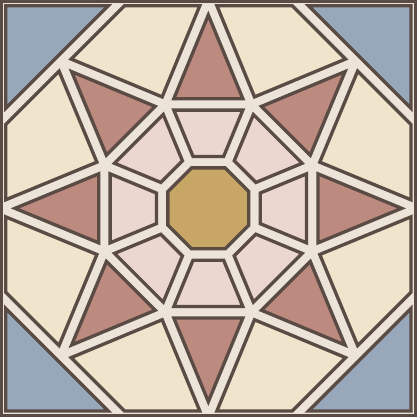}}\hspace{0.35em} Rosace: Serving Many Few-Step Diffusion Models\\for Image Generation and Editing}

\author{%
  {Yipeng Shen$^{1}$\quad Qianxu Wang$^{1}$\quad Jianwen Wu$^{1}$\quad Meiling Wang$^{1}$}\quad Mingyan Yang$^{1}$\\[3pt]
  {Haoran Qiu$^{2}$\quad Mahad Faruqi$^{1}$\quad Haoran You$^{1}$}\\[5pt]
  $^{1}$Purdue University\qquad $^{2}$Microsoft Azure Research\\[2pt]
  }

\maketitle

\begin{abstract}
Model-as-a-service platforms serve a growing catalog of image generation and editing models, many of which are now distilled from 50--100 denoising steps down to 4--8. Serving such catalogs on shared GPUs requires adapting GPU allocation to bursty demand across models and uneven costs across each model's VLM encode, DiT denoise, and VAE decode stages. 
But a model can run only on GPUs that hold its weights, and GPU memory cannot hold enough replicas of every model to cover its bursts.
Existing systems therefore either bind models to fixed GPUs, limiting where a burst can be served, or load weights from host memory on demand, which fits the service-level objective (SLO) slack of 50-step models but exceeds the sub-second slack of few-step ones.

We present \textbf{\sys}, a system for serving many few-step diffusion models on a multi-GPU node under one principle: \emph{store once, run anywhere}. To this end, its \emph{data plane} keeps the entire catalog resident across the node's GPUs by sharing the VLM across models and partitioning the shared VLM and each DiT into one slice per GPU. Using the node's fast GPU interconnect, any GPU can rebuild any DiT from peer slices within one denoising step. Its \emph{execution plane} decouples the three stages from fixed GPUs: each stage and each denoising step runs on any number of GPUs, using streamed VLM encoding, sequence-parallel DiT denoising, and strip-wise VAE decoding. At stage and step boundaries, its \emph{control plane} assigns each request the fewest GPUs to meet its deadline, lends idle GPUs under light load, and sheds infeasible requests under overload. On an NVLink-connected 8$\times$H100 node serving ten models, \sys improves SLO attainment by up to 56.2 points over DiFlow, the strongest baseline, and sustains up to 5.7$\times$ its load at 80\% SLO attainment.

\end{abstract}

\section{Introduction}
\label{sec:intro}

\begin{figure*}[t]
  \centering
  \includegraphics[width=\textwidth]{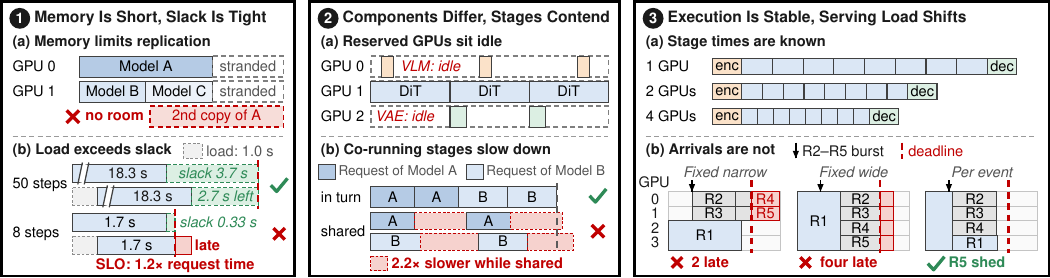}
  \caption{Challenges in serving catalogs of few-step diffusion models.
  \step{1}~GPU memory limits replication, and loading from host memory can exceed few-step slack.
  \step{2}~Dedicated stage GPUs sit idle between short stages; colocated stages slow each other.
  \step{3}~Requests are heterogeneous and bursty, so GPU allocation must adapt online.}
  \label{fig:challenge}
\end{figure*}

Image generation and editing models~\cite{google2025nanobanana,google2025nanobananapro,google2026nanobanana21,openai2025chatgptimages,openai2026chatgptimages25,wang2025seededit3,microsoft2025maiimage1,microsoft2026maiimage2,wu2025qwenimage,yin2025qwenimagelayered,qwenimagelightning,seedream2025seedream4,bytedance2026seedream5,blackforestlabs2025flux2,blackforestlabs2026flux3,longcatimage} are now widely used in creative applications, such as Google's Gemini Image (Nano Banana)~\cite{google2025nanobanana,google2025nanobananapro,google2026nanobanana21}, OpenAI's GPT Image~\cite{openai2025chatgptimages,openai2026chatgptimages25}, Microsoft's MAI-Image~\cite{microsoft2025maiimage1,microsoft2026maiimage2}, and Alibaba's Qwen-Image~\cite{wu2025qwenimage,yin2025qwenimagelayered,qwenimagelightning}.
These models mostly run as a three-stage pipeline: a vision-language model (VLM)~\cite{qwen25vl} encodes the inputs, a diffusion transformer (DiT)~\cite{dit} iteratively denoises latents, and a variational autoencoder (VAE)~\cite{vae} decodes them into pixels.
Rather than being released as standalone models, current generative models are typically offered as model families, comprising variants that trade off cost and capability~\cite{blackforestlabs2025flux2,wu2025qwenimage,minimaxh3}, or share the same architecture while specializing in different tasks~\cite{fluxkontext,hilotoken} such as generative fill~\cite{adobe2025generativefill}, object removal~\cite{adobe2025remove}, and super-resolution~\cite{yu2025zipir}.
Model-as-a-service (MaaS) platforms~\cite{modelstudio,fal,replicate,adobefirefly,nunchux} therefore host a growing catalog of models on their own GPU clusters behind APIs, where even a single endpoint must handle requests with configurable parameters such as image resolution and the number of reference images.

Most endpoints' requests arrive in bursts~\cite{serverlesst2i,alibaba-t2i-trace}, and unlike LLM serving, diffusion serving cannot absorb a burst by batching.
LLM serving absorbs a burst largely by batching, since a batch of decoding requests takes little longer than a single request.
Diffusion is compute-bound instead~\cite{argus,ddit}: batching two to eight Qwen-Image requests raises throughput by at most 10\%, while each request takes 1.9--7.3$\times$ as long (\cref{tab:contention}), far beyond what a service-level objective (SLO) allows.
A burst therefore needs about one GPU per request, each holding a whole replica of the model.

Supplying these replicas is where serving a catalog of few-step models breaks down.
A platform conventionally keeps replicas resident in GPU memory or loads them on demand, and neither works.
\textit{\textbf{First}}, resident replicas outgrow GPU memory at any HBM size: each model can burst at any time, so the replicas of all models must be resident at once, which takes several copies of the whole catalog.
Moreover, keeping each replica whole on one GPU strands memory: an 80~GiB H100 holding one 54~GiB Qwen-Image pipeline has 26~GiB left, which fits no pipeline in our catalog.
As a result, even a node of eight 180~GB B200s holds only four replicas of each model in the five-model Qwen-Image family~\cite{wu2025qwenimage}, whose weights total 269~GiB.
\textit{\textbf{Second}}, loading replicas on demand from pinned host memory runs out of slack.
Transferring Qwen-Image takes about 1.0~s, which fits within the 3.7~s of slack that a 1.2$\times$ SLO leaves a 50-step request of 18.3~s.
However, MaaS platforms have recently made few-step distilled models~\cite{hilotoken,dmd,dmd2,qwenimagelightning,zimage,yang2026repfrechet} the default: with eight or fewer steps, a request finishes in 1.7~s and has only 0.33~s of slack, a third of the transfer.
Few-step catalogs thus have neither the memory to keep replicas resident nor the time to load them.

Existing systems rest on assumptions that a large catalog of few-step diffusion models breaks.
LLM multiplexing systems such as MuxServe~\cite{muxserve} colocate models under a placement chosen in advance, so they can ease a burst only by batching, which helps diffusion little.
LLM autoscaling systems add replicas on demand.
Aegaeon~\cite{aegaeon} loads them from host memory and hides the delay behind buffered output tokens, but a few-step request has no tokens to buffer.
BlitzScale~\cite{blitzscale} copies a running replica over NVLink onto a spare GPU, but a node holding a catalog has no spare GPU, only stranded memory.
Stage-disaggregated systems~\cite{qiu2025modserve,tridentserve} split the pipeline's stages across GPUs instead, but fix which stages a GPU holds until the next re-plan, leaving GPUs that hold a short stage idle in between.
Systems built for diffusion share these limits.
Diffusion schedulers~\cite{tetriserve,gfdit,genserve,ddit} adapt parallelism at step granularity, but assume every model is already on every GPU.
Multi-model diffusion systems~\cite{diflow,serverlesst2i} scale components separately, but load missing ones from host memory.
None of these systems lets an idle GPU immediately run any stage of any model without replicating weights on every GPU, reserving GPUs for a stage, or loading from host memory.

To bridge this gap, we present \textbf{\sys}, a serving system for many few-step diffusion models on a multi-GPU node with a fast GPU interconnect, built on one principle: \emph{store once, run anywhere}.
Realizing it raises three questions:
\textit{\textbf{First}, how can every model reach any GPU within the memory budget and within the slack of a few-step request?}
Because a model can neither be replicated across all GPUs nor loaded from the host within its slack (\step{1} in \cref{fig:challenge}), it must stay in GPU memory as a single copy, yet storing it whole leaves its GPU no room for another model's replica.
The \emph{data plane} of \sys therefore slices rather than replicates: it keeps one copy of the VLM for all models that share it, stores the VLM and every DiT as one slice per GPU, so the whole catalog stays resident and every GPU keeps the same free memory.
Any GPU then rebuilds a full DiT from peer GPUs' slices over NVLink in 148~ms under serving load, 5$\times$ faster than from host memory, and overlaps the rebuild with the first denoising step.
\textit{\textbf{Second}, how can stages with different resource demands share the same GPUs?}
Our profiling shows that the VLM holds 29--57\% of a pipeline's weights but accounts for 2--5\% of latency, while the DiT accounts for 85--93\%.
Reserving GPUs for short stages leaves them idle between invocations, whereas running stages concurrently on one GPU introduces contention (\step{2} in \cref{fig:challenge}).
\sys's \emph{execution plane} decomposes a request into a series of \emph{events} covering encoding, each denoising step, and decoding, letting each event hold GPUs only while it runs.
Encoding streams VLM layers from peer GPUs, each denoising step can form a sequence-parallel (SP) group of any width up to the size of the node, and decoding distributes image strips across GPUs. For a 2K Qwen-Image decode, this cuts peak activation memory from 16.5~GiB on one GPU to 2.2~GiB per GPU on eight GPUs.
\textit{\textbf{Third}, how can the node schedule every request's execution without knowing what arrives next?}
Requests need different numbers of GPUs to meet their deadlines, and they arrive in unpredictable bursts that alternate between idle gaps and sudden overload (\step{3} in \cref{fig:challenge}), so static schedules break down.
Although arrivals are hard to predict, execution is not: an event's time at each SP width can be profiled in a single pass, and a request's denoising time has a coefficient of variation of only 0.2\% (median across 64 configurations).
\sys's \emph{control plane} therefore schedules reactively at event boundaries, using these estimates and each request's remaining time to select the narrowest width predicted to meet its deadline.
Under light load, it lends spare GPUs to speed up execution; under overload, it sheds requests that would miss their deadlines at every width, freeing GPUs for requests that can still finish on time.
In summary, this paper makes the following contributions:

\begin{itemize}[leftmargin=*,itemsep=4pt,topsep=2pt,parsep=0pt]

\item We characterize few-step diffusion serving, quantifying the memory cost of replication, the latency of host loading, stage asymmetry, cross-stage interference, and how predictable events are, which motivate our design (\cref{sec:char}).

\item We design \sys{} around \emph{store once, run anywhere}: a data plane that rebuilds any DiT from peer slices in one denoising step (\cref{sec:design:data}), an execution plane that runs each stage and step as an event (\cref{sec:design:exec}), and a control plane that reallocates GPUs at event boundaries (\cref{sec:design:control}); \sys scales out across nodes with a simple global scheduler (\cref{sec:design:multinode}).

\item We implement \sys{} in 17K lines of code. On an 8$\times$H100 NVLink node with ten models, it improves SLO attainment by up to 56.2 points over DiFlow, the strongest baseline, and sustains $5.7\times$ its load at 80\% attainment.

\end{itemize}
\section{Background}
\label{sec:background}

\begin{figure}[t]
  \centering
  \captionsetup[subfigure]{position=top,skip=1pt}
  \begin{subfigure}[t]{1.75in}
    \centering
    \caption{Pipeline}
    \label{fig:1_pipeline}
    \includegraphics{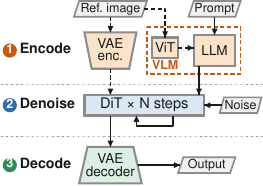}
  \end{subfigure}\hfill
  \begin{subfigure}[t]{1.5in}
    \centering
    \caption{Text-encoder size}
    \label{fig:2_encoder-trend}
    \includegraphics{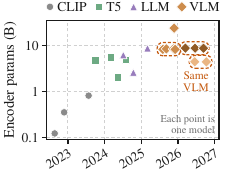}
  \end{subfigure}
  \caption{(a)~The stages of an image-generation pipeline; dashed arrows apply only to edits. (b)~Text-encoder size by release date; each dashed group shares the same VLM.}
  \label{fig:bg:models}
\end{figure}

\paragraph{Diffusion-based generative models.}
State-of-the-art image generation models are diffusion models that run in three stages (\cref{fig:1_pipeline}): in encoding, a text or vision-language encoder~\cite{clip,t5,qwen25vl} turns the inputs into conditioning states; in denoising, a DiT~\cite{dit} iteratively refines noisy latents over a fixed number of steps; and in decoding, a VAE~\cite{vae} maps the final latents to pixels.
Text-to-image (T2I) requests encode only a prompt; image-to-image (I2I) edits also encode reference images with the VLM and the VAE encoder, whose latents extend the DiT input.
For stronger multimodal understanding, frontier models are replacing text encoders~\cite{clip,t5} with frozen pretrained VLMs (\cref{fig:2_encoder-trend}), which now hold 29--57\% of pipeline weights.
Models often share the same VLM, e.g., Qwen-Image~\cite{wu2025qwenimage} and the LongCat-Image series~\cite{longcatimage} both use Qwen2.5-VL-7B~\cite{qwen25vl}.
Meanwhile, step distillation~\cite{dmd,dmd2,qwenimagelightning,yang2026repfrechet,hilotoken} cuts denoising from 50--100 steps to 8 or fewer and typically also removes classifier-free guidance, halving the work per step. Only denoising gets shorter: the architecture and weight size are unchanged, so a few-step model needs as much memory as its 50-step original.

\paragraph{Sequence parallelism (SP).}
SP runs each denoising step of a DiT on multiple GPUs~\cite{ulysses,xdit,swiftfusion}: each GPU holds the full DiT weights, processes a shard of the latent tokens, and exchanges activations in every attention block. We refer to the number of GPUs that run a request as its \emph{SP width}.

\begin{figure}[t]
  \centering
  \captionsetup[subfigure]{skip=1pt}
  \includegraphics[width=\columnwidth]{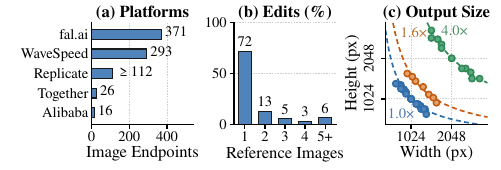}
  \caption{Heterogeneity of MaaS workloads. (a)~Generation and editing endpoints per platform. (b)~Reference images per edit, over 11{,}693 edits on a public MaaS site. (c)~Output sizes recommended by the model cards of 8 image models.}
  \label{fig:workload}
\end{figure}

\paragraph{MaaS workloads.}
MaaS workloads are both heterogeneous and bursty.
Requests differ widely (\cref{fig:workload}): platforms list up to hundreds of image endpoints~\cite{fal}, edit requests carry one to five or more reference images, and recommended output sizes span three tiers from $1024^2$ to $2048^2$, a $4\times$ range in pixels.
Demand is also bursty: in a public text-to-image trace~\cite{alibaba-t2i-trace}, the busiest minute of the median hour sees 3.6$\times$ the hour's mean rate, against 1.7$\times$ for Poisson arrivals at the same rate.

\paragraph{Serving goal.}
We target a single multi-GPU node with a fast GPU interconnect (e.g., NVLink) that serves a catalog of few-step models.
On our H100 node, each GPU exchanges data with its peers at about 365~GiB/s, roughly seven times the 51~GiB/s at which it loads from pinned host memory.
Let $S$ be a request's latency when it runs alone on one GPU with its weights resident.
Its SLO is $\alpha S$ ($\alpha=1.2$ by default), which leaves $(\alpha-1)S$ of \emph{slack} for queueing, weight loading, and other overheads.
Our goal is to maximize \emph{SLO attainment}, the fraction of requests that meet their deadlines; we also report the highest request rate the node sustains at a target attainment and each request's end-to-end latency.

\section{Characterization and Motivating Analysis}
\label{sec:char}

\subsection{Memory Is Short, Slack Is Tight}
\label{sec:char:memory}

\begin{figure}[t]
  \centering
  \includegraphics[width=\columnwidth]{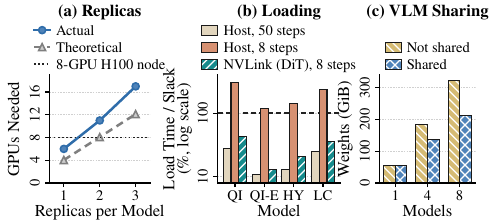}
  \caption{(a)~Actual and theoretical numbers of GPUs needed to hold $n$ replicas of 8 models. (b)~Time to transfer a model's weights to a GPU, as a share of the request's SLO slack. (c)~Weights of 1, 4, and 8 models w/ and w/o a shared VLM.}
  \label{fig:char:memory}
\end{figure}

\paragraph{Whole replicas strand GPU memory.}
When a model's demand spikes, it needs several replicas at once, because batching helps little: two requests batched in one step take 1.9--2.0$\times$ as long as one.
Counting weights alone, the \nmodels models (15B--29B parameters each) need 322~GiB in total, so our eight 80~GiB H100s (640~GiB) can hold every model once but not twice (\cref{fig:char:memory}a).
Placing each replica whole on one GPU wastes even more memory: because a model cannot span GPUs, packing the replicas takes 36--49\% more GPUs than the ideal of total weight size divided by GPU capacity.
For example, the largest model (53.8~GiB) leaves 25.9~GiB free on its GPU, too little for even the smallest model (27.3~GiB).
Such \emph{stranded memory} is unavoidable unless models are split.

\paragraph{Distillation puts host loading outside the deadline.}
Rather than keeping extra replicas resident, the platform can load one from pinned host memory when a burst arrives.
At 50 denoising steps, this transfer consumes only 11--27\% of a request's slack across our models (\cref{fig:char:memory}b).
Distilling to 8 steps cuts end-to-end latency, but it also shrinks the slack under the same SLO of $1.2S$ (e.g., from 3.7~s to 0.33~s for Qwen-Image), while the weights stay the same, so the transfer now takes 1.1--3.0$\times$ the slack.
Thus, even a request that finds an idle GPU misses its deadline if it must wait for the transfer.

\paragraph{Peer GPUs can supply weights within the slack.}
GPU memory is scarce in part because whole-model placement duplicates encoder weights across models that share a pretrained VLM (\cref{fig:2_encoder-trend}).
Storing each shared VLM checkpoint once reduces the catalog's weight footprint by 34\% (\cref{fig:char:memory}c).
Distributing the weights evenly across the node avoids stranding memory on individual GPUs: each GPU then holds about 27~GiB of slices and has 53~GiB free, enough to rebuild any DiT in the catalog.
For Qwen-Image's 38~GiB DiT, a GPU rebuilds it from peer slices over NVLink in 145--148~ms at the median under serving load, within a single denoising step, compared with 740~ms to load it from pinned host memory.

\insight{1}{Rather than replicating models or reloading them from host memory on demand, we can load each model once, sliced across all GPUs, and let any GPU rebuild a model from its peers within a request's slack (\cref{sec:design:data}).}

\subsection{Components Differ, Stages Contend}
\label{sec:char:stages}

\begin{figure}[t]
  \centering
  \includegraphics[width=\columnwidth]{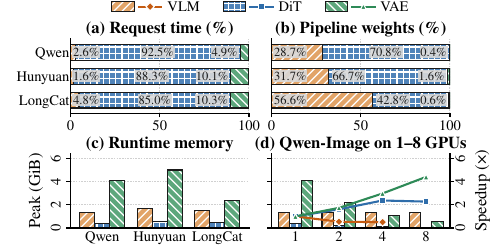}

  \caption{Per stage, (a)~share of request time, (b)~share of pipeline weights, and (c)~peak runtime memory, for one request on one GPU (8 steps, no CFG; HunyuanImage-2.1 at $2048^2$, the others at $1024^2$). (d)~Qwen-Image at $1024^2$ on 1--8 GPUs: peak memory per GPU (bars) and speedup (lines); VLM bars stay on one GPU, its line uses tensor parallelism.}
  \label{fig:char:stages}
\end{figure}

\paragraph{Asymmetric stages need different GPU allocations.}
Once any GPU can access a model's weights, the platform can choose where to run each stage.
The stages differ in both execution time and memory footprint (\cref{fig:char:stages}a--c).
The VLM holds 29--57\% of pipeline weights but accounts for only 2--5\% of request latency.
DiT denoising accounts for 85--93\%.
VAE decoding takes only 5--10\%, yet its peak runtime memory is 2.4--5.0~GiB, or 5--12$\times$ that of a denoising step.
Dedicating GPUs to stages leaves capacity idle between invocations of short stages: a GPU reserved for encoding is busy only 21--37\% of the time.
Reserving it and another for decoding removes a quarter of the node's denoising capacity and costs 31--39 points of SLO attainment under heavy load (\cref{sec:eval:planes}).
A fixed GPU group per request poses a different problem.
For a $1024^2$ Qwen-Image request, a DiT step runs 2.4$\times$ faster on four GPUs and decoding runs 4.4$\times$ faster on eight, each relative to one GPU.
The 7B VLM encoder, however, is already slower on two GPUs than on one (\cref{fig:char:stages}d).

\paragraph{Concurrent stages contend on a GPU.}
One way to avoid reserving a GPU for a short stage is to run it alongside a denoising step.
We pair a DiT step with a VLM encode, a VAE decode, or another DiT step on one H100 (\cref{tab:contention}).
Across these pairings and three sharing modes, aggregate throughput ranges from 0.91$\times$ to 1.16$\times$ that of sequential execution, while individual operations take 1.3--3.8$\times$ as long.
Even when throughput improves, both requests lose slack.

\begin{table}[t]
  \footnotesize
  \renewcommand{\arraystretch}{1.1}
  \setlength{\tabcolsep}{2pt}
  \setlength{\heavyrulewidth}{1.2pt}\setlength{\cmidrulewidth}{0.8pt}
  \newcommand{\g}{\hspace{5pt}}%
  \newcolumntype{N}{>{\fontsize{8.5}{9.5}\selectfont}w{c}{15.5pt}}%
  \newcolumntype{M}{>{\fontsize{8.5}{9.5}\selectfont}w{c}{15pt}}%
  \begin{tabular*}{\columnwidth}{@{}l@{\hspace{5.5pt}}NN@{\g}NN@{\g}NN@{\extracolsep{\fill}}l@{\extracolsep{0pt}\hspace{4pt}}l MMM@{}}
    \cmidrule[\heavyrulewidth]{1-7}\cmidrule[\heavyrulewidth]{8-12}
    & \multicolumn{2}{@{}c@{\g}}{DiT+DiT} & \multicolumn{2}{@{}c@{\g}}{DiT+Dec.} & \multicolumn{2}{@{}c@{}}{DiT+VLM}
    & \multicolumn{2}{@{}l}{Batch} & \multicolumn{1}{c}{2} & \multicolumn{1}{c}{4} & \multicolumn{1}{c@{}}{8} \\
    \cmidrule(r{5pt}){2-3}\cmidrule(r{5pt}){4-5}\cmidrule{6-7}\cmidrule{8-12}
    Processes & 2.19 & 2.17 & 2.15 & 2.26 & 1.90 & 1.82 & T2I & 1K & 1.91 & 3.74 & 7.29 \\
    Streams   & 2.33 & 1.61 & 3.83 & 1.27 & 1.48 & 2.06 & T2I & 2K & 1.99 & 3.98 & 7.92 \\
    SM split  & 2.26 & 1.82 & 2.21 & 1.72 & 2.23 & 1.42 & I2I & 2K & 2.01 & 4.01 & 8.07 \\
    \cmidrule[\heavyrulewidth]{1-7}\cmidrule[\heavyrulewidth]{8-12}
  \end{tabular*}
  \caption{Slowdown = Step latency with sharing / Step latency running alone. Left: co-running stages (1K), one value per stage of each pair. Right: batching, $b$ requests in one DiT step.}
  \label{tab:contention}
\end{table}

\paragraph{Stage and step boundaries are natural release points.}
Each stage can release its GPUs when it finishes, allowing the next stage to run at a width suited to its needs.
Denoising, however, accounts for 85--93\% of request latency, so releasing GPUs only between stages would leave the GPU group fixed for most of the request.
Each denoising step offers an earlier release point: once a step finishes, its GPUs can be reassigned and a new group chosen for the next step.

\insight{2}{Rather than pinning stages to dedicated GPUs or sharing GPUs among them, we can run each stage and each denoising step as a separate event that holds its GPUs exclusively at a width suited to its stage and releases them when done, avoiding idle reservations and contention (\cref{sec:design:exec}).}

\subsection{Execution Is Stable, Serving Load Shifts}
\label{sec:char:serving}

\paragraph{Event durations are predictable.}
Once any GPU can run any event, the only decisions left are when each event (an encode, a denoising step, or a decode) runs and on how many GPUs.
An event's computation is fixed by its configuration (the model, output resolution, number of reference images, and width), so it takes almost the same time on every run.
The coefficient of variation of a request's denoising time is 0.2\% at the median across 64 configurations.
Encoding and decoding vary slightly more, but each runs once per request and is short: at the 95th percentile, an encode deviates from its median by at most 1.3\% of the request's latency, and a decode by at most 0.7\%.
One profiling pass therefore yields every event's duration in every configuration and at every width.

\begin{figure}[t]
  \centering
  \includegraphics[width=\columnwidth]{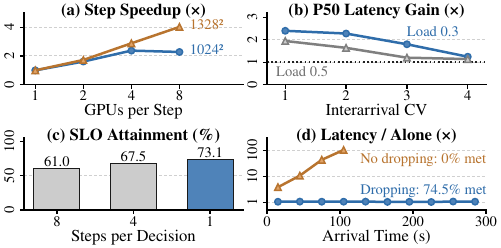}

  \caption{(a)~Speedup of a Qwen-Image step over one GPU, run alone. (b)~Median-latency gain from lending idle GPUs, vs.\ fixed width~1 (CV${}=1$: Poisson). (c)~SLO attainment by how often the width is re-decided. (d)~Median latency relative to running alone, per 30-s arrival window, w/ and w/o shedding hopeless requests. (b)--(d): \nmodels models, SLO $1.2S$.}
  \label{fig:char:serving}
\end{figure}

\paragraph{No fixed allocation survives shifting load.}
No single width suits every request: run alone, a Qwen-Image denoising step speeds up only \val{2.4}$\times$ on four GPUs at $1024^2$ and gains nothing beyond, but \val{4.0}$\times$ on eight GPUs at $1328^2$ (\cref{fig:char:serving}a).
Nor does any width suit every load.
We serve the \nmodels models under an SLO of $1.2S$ and vary only the allocation policy.
Under light load with Poisson arrivals, lending idle GPUs to running requests cuts median latency by 1.9--2.4$\times$ compared with holding every request at width 1, though the gain shrinks as arrivals grow burstier (\cref{fig:char:serving}b).
Under a burst of 3 requests/s (load 1.07), a request that keeps borrowed GPUs makes new arrivals wait: choosing the width once per request meets 61.0\% of deadlines, every four steps 67.5\%, and every step 73.1\% (\cref{fig:char:serving}c).
Once the burst exceeds the node's capacity, delays cascade, as late requests need more GPUs to catch up: without shedding hopeless requests, latency exceeds \val{100}$\times$ that of running alone within \val{120}~s and none meets its deadline, while shedding keeps 74.5\% on time (\cref{fig:char:serving}d).

\paragraph{Event-boundary scheduling requires no arrival forecast.}
At each event boundary, profiled durations estimate how long each request would take to finish at each feasible width.
Comparing these estimates with the time left until the request's deadline gives the narrowest width predicted to suffice.
Idle GPUs can be lent to accelerate an event and reclaimed when it ends.
Under overload, if even the fastest feasible execution would miss a request's deadline, shedding it preserves GPU time for requests that can still finish on time.

\insight{3}{Rather than fixing each request's width for many steps at a time, we can re-decide it at every event boundary: profiled durations predict the narrowest width that meets its deadline, so allocations follow shifting load (\cref{sec:design:control}).}
\makeatletter
\renewcommand\paragraph{\@startsection{paragraph}{4}{\z@}{0.6ex \@plus .3ex \@minus .1ex}{-1em}{\normalfont\normalsize\bfseries}}
\makeatother
\section{The Proposed \sys System}
\label{sec:design}

\begin{figure}[t]
    \centering
    \includegraphics[width=\columnwidth]{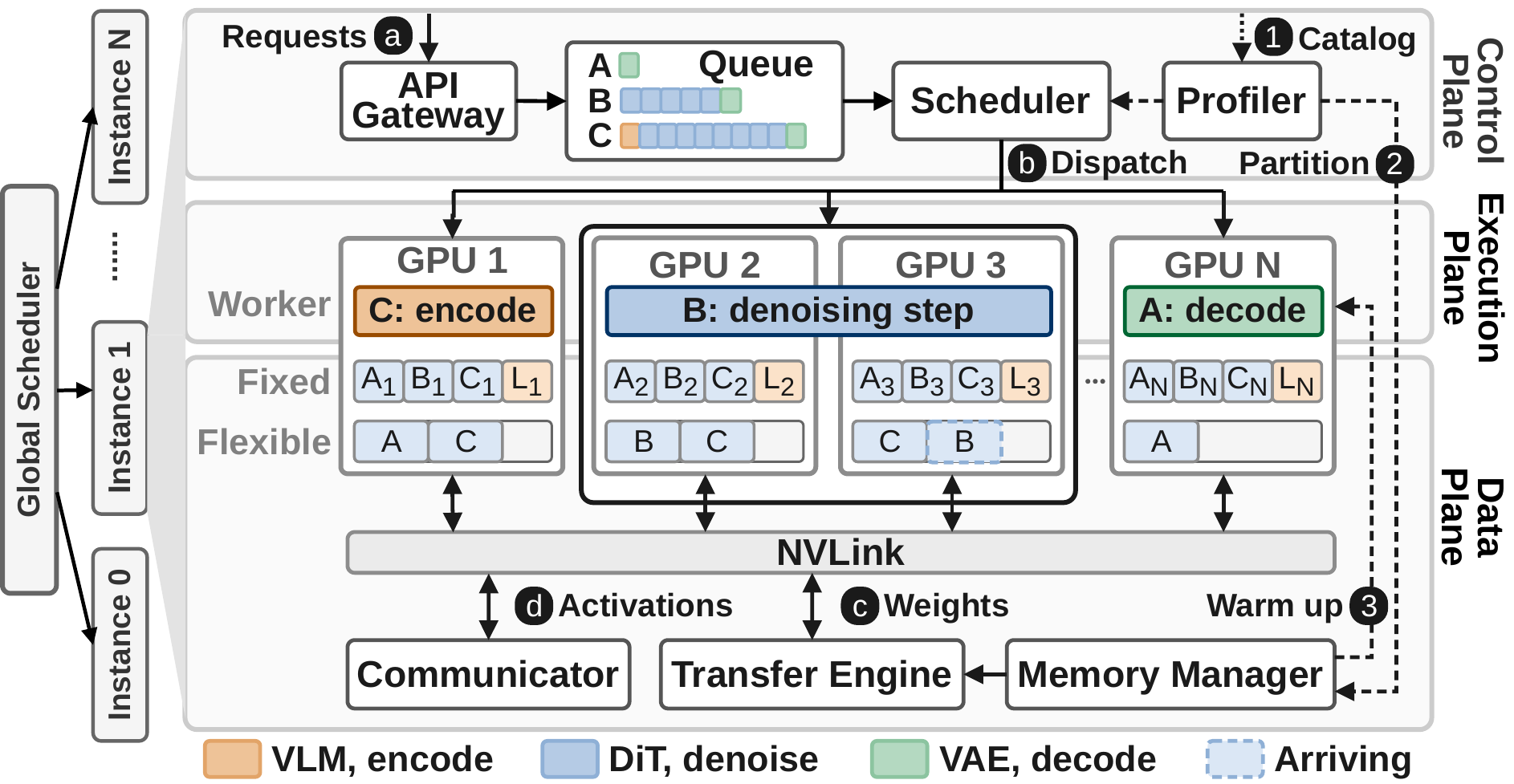}
    \caption{Architecture of \sys. Dashed arrows are the setup steps~\step{1}--\step{3}, solid arrows the path of a request~\step{a}--\step{d}.}
    \label{fig:overview}
\end{figure}

\paragraph{System overview.}
\sys serves a catalog of few-step diffusion models on one or more nodes, each with a fast interconnect, and aims to meet the SLOs of as many requests as its GPUs allow. It follows the \emph{store once, run anywhere} principle with three planes, as illustrated in~\cref{fig:overview}.
The \emph{data plane} keeps one copy of each shared VLM and distributes each DiT as slices across the GPUs, so any GPU can rebuild a DiT from its peers' slices (\cref{sec:design:data}).
The \emph{execution plane} runs encoding, each denoising step, and decoding as separate events on per-GPU workers (\cref{sec:design:exec}).
At each event boundary, the \emph{control plane} uses profiled event durations and request deadlines to decide which events run next and on which GPUs (\cref{sec:design:control}).
Beyond one node, a global scheduler places models on nodes and routes each request to one of them (\cref{sec:design:multinode}).
The planes work in two phases: a one-time setup prepares the profiles, memory layout, and workers that serving relies on (dashed arrows in \cref{fig:overview}), and the request path then carries each request through the planes (solid arrows).

\paragraph{Setup and request path}
Before serving the first request, \sys prepares its planes in three steps. \step{1}~It profiles each model's stage latency and peak memory across supported request configurations and widths. Profiling takes about \val{3} minutes per model, and the resulting profiles can be reused across restarts and catalogs.
\step{2}~The memory manager uses these profiles to partition GPU memory and checks that every request class (a model, an output resolution, and a number of reference images) has a feasible allocation. 
\step{3}~Workers load their weight slices, map peer memory, build the communicator, and warm up each stage once. During the runtime, each request follows four steps.
\step{a}~The API gateway enqueues each incoming request. \step{b}~At an event boundary, the scheduler admits eligible requests and dispatches ready events to GPU workers. \step{c}~If a worker needs weights from its peers, the transfer engine supplies them in execution order so computation can begin before the transfer completes. \step{d}~Workers exchange activations through the communicator as the event runs and become free when the event finishes.

\subsection{\sys: Data Plane}
\label{sec:design:data}

To address the memory and slack limits of \cref{sec:char:memory}, the data plane keeps the catalog resident across $N$ GPUs and supplies each GPU with weights within a few-step request's slack.
It gives every GPU the same memory layout (\cref{sec:design:data:layout}), slices the shared VLM and each DiT across GPUs and rebuilds any DiT on demand (\cref{sec:design:data:slices}), and coordinates weight transfers and activation exchanges over NVLink (\cref{sec:design:data:traffic}).

\subsubsection{Memory Layout and Capacity Sizing}
\label{sec:design:data:layout}

\begin{figure}[t]
    \centering
    \includegraphics[width=\columnwidth]{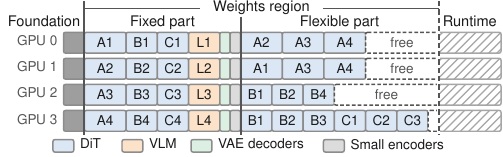}
    \caption{Memory map and model slicing of the data plane.}
    \label{fig:a41fig1}
\end{figure}

At startup, a central \emph{memory manager} divides every GPU's memory into the same three regions (\cref{fig:a41fig1}): foundation, weights, and runtime.
(1)~The foundation region holds persistent worker state, including the process and kernels, communication buffers, and tensors retained across steps.
(2)~The weights region has a fixed part and a flexible part. On each GPU, the fixed part holds small components whole, including VAE decoders and small encoders, and one of $N$ slices of each shared VLM and each DiT. The flexible part holds DiT blocks fetched from peers. Together with the local slice, these blocks form a rebuilt DiT. The memory manager tracks which GPUs hold each rebuilt DiT.
(3)~The runtime region holds the active stage's tensors, plus a small buffer for VLM layers streamed from peers during encoding (\cref{sec:design:exec}). Each worker runs one event at a time, so events reuse the same workspace. A memory guard limits PyTorch's caching pool to the runtime region's capacity.\looseness=-1

During partitioning, step~\step{2} in \cref{fig:overview}, the manager first reserves the foundation region and the fixed part, then reserves enough space in the flexible part for any GPU to rebuild the largest DiT. It uses the remaining capacity to filter execution plans by their profiled peak memory.
Startup succeeds only if these reservations fit and every stage of every request class has at least one feasible plan. If either condition fails, the manager reports the cause and aborts. Otherwise, it sizes the runtime region to the largest peak among the feasible plans and assigns the remaining capacity to the flexible part for additional rebuilt DiTs.

\subsubsection{Slicing and Rebuilding}
\label{sec:design:data:slices}

To keep the catalog resident while letting any GPU run any model, \sys slices each DiT across the node's $N$ GPUs in the fixed part: block $b$ resides on GPU $b \bmod N$, while non-block tensors, under 1\% of a DiT, are replicated on every GPU.
Each shared VLM is stored once across all models that use it, sliced layer by layer across the GPUs' fixed parts with layer $l$ on GPU $l \bmod N$.
Slices in the fixed part are never moved or evicted, so every model stays resident on the node. Since placement is fixed, any GPU can locate any block or layer from its index alone (GPU $b \bmod N$), without coordination.
Across our \nmodels-model catalog on eight GPUs, VLM sharing cuts the total weight footprint by \val{34}\%. Thus, each GPU holds \val{23.3}--\val{27.7}~GiB of permanent weights, leaving over \val{50}~GiB free for DiT rebuilding plus the other two regions.

When a worker needs a DiT it has not rebuilt locally, it uses its local slice in place and pulls the missing blocks from peer GPUs over NVLink into the flexible part.
Under serving load, rebuilding the largest DiT takes \val{145}--\val{148}~ms at the median, less than one \val{182}~ms denoising step of that model and far below the \val{740}~ms that loading from pinned host memory takes.
Unlike FSDP-based engines such as xDiT~\cite{xdit}, which gather and free every block at every step, \sys rebuilds a DiT once and keeps the rebuilt DiT in the flexible part across steps and requests.
When space is needed, the memory manager evicts the least recently used idle DiT by releasing its blocks in the flexible part; its underlying slices remain in place.
Unlike a DiT, a VLM runs only one forward pass per request, so \sys never rebuilds a whole VLM; instead, the execution plane streams its layers one at a time into the runtime region (\cref{sec:design:exec}).\looseness=-1

\begin{figure}[t]
    \centering
    \includegraphics[width=\columnwidth]{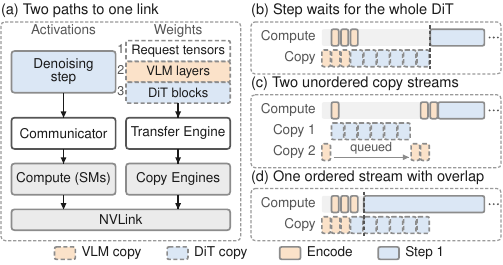}
    \caption{Moving bytes over NVLink: (a)~the two hardware paths; (b)--(d)~a cold request up to its first denoising step.}
    \label{fig:a41fig2}
\end{figure}

\subsubsection{NVLink Communication}
\label{sec:design:data:traffic}

Dynamic GPU grouping and on-demand rebuilding generate two kinds of NVLink traffic, which take separate hardware paths sharing each GPU's NVLink (\cref{fig:a41fig2}a). Activation exchanges run on SMs and must follow GPU groups that change at every step; weight transfers run on copy engines and must not let urgent copies queue behind a rebuild's bulk copies.

\paragraph{Activation exchange across GPU groups.}
The scheduler can regroup GPUs at each denoising step, but each NCCL communicator has fixed membership~\cite{nccl}. TetriServe~\cite{tetriserve} pre-creates communicators for every GPU subset; on our 8$\times$H100 node, the \val{99} groups of 2, 4, or 8 GPUs take \val{10.6}~GiB per GPU (\val{3.7}~GiB with memory-saving settings).
\sys instead uses its own communicator. At startup, each GPU allocates one receive buffer and maps it into all peers. Each collective takes the event's GPU list and runs a single Triton kernel that writes to peer buffers, signals arrival, and reads incoming chunks in the caller's layout. Per-pair sequence numbers track buffer slots across group changes.
The communicator uses \val{164}~MiB per GPU for all groups, versus \val{10.6}~GiB for NCCL. At widths 2, 4, and 8, Qwen-Image denoising steps run \val{3}--\val{16}\% faster than with NCCL, with bit-identical outputs.

\paragraph{Scheduling weight transfers.}
Copy engines ignore stream priorities: during a DiT rebuild, a copy issued on another stream of the same process waits behind the queued copies, stalling the VLM layers of a running encode (\cref{fig:a41fig2}c). \sys therefore schedules NVLink copies itself, with three mechanisms.
(1)~\emph{Chunked single stream:} each worker issues all its copies on one transfer stream, in \val{256}~MiB chunks with at most two in flight, so an urgent copy waits behind at most two chunks; request tensors go before VLM layers, and VLM layers before DiT blocks.
(2)~\emph{Cross-worker priority:} a shared priority table makes lower-priority pulls from other workers yield a shared source GPU to urgent ones. The median wait for an urgent pull is \val{0.11}~ms.
(3)~\emph{Ordered rebuilding:} the transfer engine fetches DiT blocks in forward-pass order so denoising can begin while later blocks arrive (\cref{fig:a41fig2}b,d). Under load, receiving all missing Qwen-Image blocks takes \val{145}--\val{148}~ms, yet the first step takes only \val{8.2}--\val{14.3}~ms longer than with all weights already local. On the peers that supply the blocks, denoising steps slow by \val{0.7}--\val{1.0}\% at the median.

\begin{figure}[t]
  \centering
  \includegraphics[width=\columnwidth]{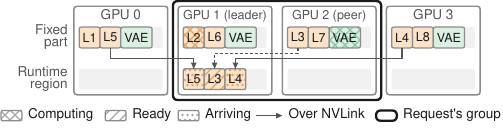}
  \caption{VLM layer streaming in a group of width $w=2$: the leader runs the VLM and fetches missing layers just in time, while the peer GPU runs VAE encoding in parallel.}
  \label{a42fig1}
\end{figure}

\subsection{\sys: Execution Plane}
\label{sec:design:exec}

\label{sec:design:exec:events}

To address the stage asymmetry and contention of \cref{sec:char:stages}, \sys lets every stage run separately, on any GPUs, at the width that suits it.
It unifies the stages under one abstraction, the \emph{event}: an encoding pass, a single denoising step, or a decoding pass, together with its model and the GPUs it runs on.
At run time, each GPU runs one worker, whose compute stream takes all three kinds of events and runs one at a time. Workers form a group of any size for an event that needs more than one GPU and become available again when the event finishes; the request's intermediate state stays in the foundation region (\cref{sec:design:data:layout}) for its next event. Each kind of event runs in its own way: encoding streams VLM layers, denoising runs sequence parallelism on groups of any width, and decoding splits the latent into strips.

\paragraph{Streaming VLM encoding.}
\label{sec:design:exec:encode}
Because the 7B VLM is slower on two GPUs than on one (\cref{fig:char:stages}d), \sys runs it on a single GPU and streams missing layers over NVLink (\cref{a42fig1}).
The GPU uses its local slice in place and reserves three single-layer slots in its runtime region, prefetching missing layers up to two layers ahead and reusing each slot once its layer finishes.
Encoding a text prompt takes \val{39.9}~ms at the median, about a fifth of a \val{182}~ms Qwen-Image denoising step.
\sys does not cache the whole VLM in the flexible part, because each layer is used only once per request and a resident VLM would displace DiTs needed by upcoming events.
Keeping a whole VLM resident under heavy load lowers SLO attainment by \val{1.7} points, with each of the four large models missing \val{4}--\val{19} more requests out of about \val{100}.
For editing requests, the encoding event also runs the VAE encoder on the reference images, which does not depend on the VLM.
On one GPU, VAE encoding runs before the VLM on the same compute stream.
On a group of GPUs chosen by the scheduler (\cref{sec:design:control:algorithm}), \sys places each reference on the GPU that would finish it earliest, accounting for the VLM already running on the leader.

\begin{figure}[t]
  \centering
  \includegraphics[width=\columnwidth]{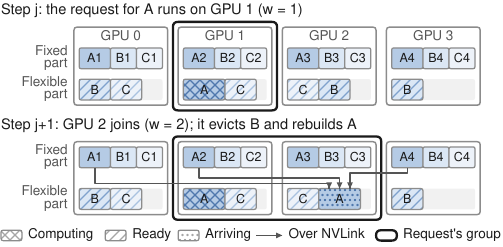}
  \caption{A denoising group widens from one GPU at step $j$ to two at step $j+1$.}
  \label{a42fig2}
\end{figure}

\paragraph{Dynamic-group denoising.}
\label{sec:design:exec:denoise}
A denoising step can run on several GPUs with sequence parallelism (SP), and the best width can differ between a request's steps, so its group may stay, widen, shrink, or move from one step to the next.
For example, in \cref{a42fig2}, GPU~2 joins GPU~1 for model A's next step: it reads the request's state that GPU~1 left, reuses the node-wide communicator, and evicts B to rebuild A from peer slices, while GPU~1 keeps its rebuilt A.
Each change thus needs only the request's state (in the foundation region), a communicator (\cref{sec:design:data:traffic}), and the model's weights (\cref{sec:design:data:slices}), all of which \sys already provides.
Regrouping is therefore fast: at the median, consecutive steps of a request are only \val{1}--\val{2}~ms apart whether the group stays, widens, or shrinks.
On two H100s with $1024^2$ FLUX images, a TetriServe~\cite{tetriserve} round boundary takes \val{31}--\val{42}~ms even with a fixed group: each round redoes xDiT setup, gathers the latent, and empties PyTorch's cache. TetriServe thus reschedules only every few steps, while \sys regroups at every step.

\begin{figure}[t]
  \centering
  \includegraphics[width=\columnwidth]{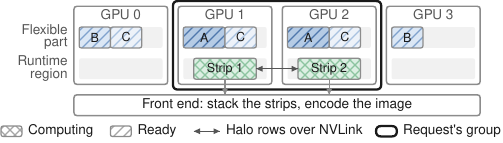}
  \caption{Strip-parallel decoding across the denoising group with boundary halo rows and global normalization.}
  \label{a42fig3}
\end{figure}

\paragraph{Strip-parallel decoding.}
\label{sec:design:exec:decode}
Decoding has the largest activation peak of the three stages: the Qwen-Image VAE needs \val{16.5}~GiB to decode a $2048^2$ image on one GPU, while no denoising step exceeds \val{3.6}~GiB.
Rather than size every GPU's runtime region for this peak, \sys splits a decode into horizontal strips across the GPUs of the request's last denoising group (\cref{a42fig3}).
Convolution layers exchange halo rows with neighboring strips, while normalization layers combine statistics and attention layers gather keys and values across the whole group, so the output matches a one-GPU decode at \val{56}~dB PSNR, visually identical.
For the same $2048^2$ image on eight GPUs, the peak drops to \val{2.2}~GiB per GPU and decoding takes \val{51}~ms instead of \val{346}~ms, \val{6.8}$\times$ faster.
Since a model family shares one small decoder, each GPU keeps every distinct decoder in its fixed part, \val{0.8}~GiB for \nmodels{} models, so any group can decode without fetching weights.

\subsection{\sys: Control Plane}
\label{sec:design:control}

With slices on every GPU and stages decoupled into events, any event can run on any GPU group, so the control plane decides only when each event runs and on which GPUs, as load bursts and shifts.
It plans again at every arrival and event boundary, predicting each request's finish time from profiled event durations, which vary little across runs (a median coefficient of variation of \val{0.2}\% for denoising; \cref{sec:char:serving}).

\subsubsection{Problem Formulation}
\label{sec:design:control:problem}
An $N$-GPU node serves $M$ models, and the scheduler seeks to maximize the number of requests completed by their deadlines. A request $r=(m_r,s_r,x_r)$ specifies a model, an output resolution, and optional reference images. It arrives at time $a_r$ with deadline $d_r=a_r+\alpha\cdot S_r$, where $S_r$ is its isolated single-GPU latency and $\alpha$ is the SLO scale ($1.2$ by default).
A plan for $r$ assigns each event $E_i=(r,G_i,k_i)$ a GPU group $G_i$ to execute task $k_i$. Event $E_0$ encodes the input, events $E_1,\ldots,E_{K_r}$ denoise it, and $E_{K_r+1}$ decodes the result. Each GPU runs at most one event at a time.
At decision time $t$, the predicted finish time of $r$ on a candidate group $G$, which runs all of $r$'s pending events ($G_i=G$), is
\begin{equation}
\hat f_r(t;G) = t + q_r(t) + (1+\mu)
\sum_{i=0}^{K_r+1} I_i
\bigl[\tau_{\rm xfer}(E_i)+\tau(E_i)\bigr].
\label{eq:finish}
\end{equation}
Here $q_r(t)$ is the queueing time until all GPUs of $G$ are free after $t$, and $I_i$ is 1 if $E_i$ is pending at $t$ and 0 if it has completed. Each pending event contributes its profiled execution time $\tau(E_i)$ and any weight-transfer delay $\tau_{\rm xfer}(E_i)$ exposed after overlap with computation. The latter is zero when $G$ already holds the required weights. We use a prediction margin of $\mu=0.1$.
At arrival, $t=a_r$ and all events are pending. At later decisions, completed events drop out of the sum, and time already spent is reflected in $t$. The scheduler tests each candidate group with $\hat f_r(t;G)\le d_r$.

\begin{algorithm}[t]
\small
\caption{A scheduling pass at time $t$, when a new request arrives or a non-encode event finishes.}
\label{alg:sched}
\begin{algorithmic}[1]
\Require waiting requests $Q$, idle GPUs $F$
\ForAll{completed events $E(r,G,k)$ with $k\ne\mathrm{enc}$} \Comment{reclaim}
  \State $F\gets F\cup G$
  \State \textbf{if} $k\ne\mathrm{dec}$ \textbf{then} $Q\gets Q\cup\{r\}$
\EndFor
\ForAll{$r\in Q$ too late even at its fastest width} \Comment{shed}
  \State $Q\gets Q\setminus\{r\}$
\EndFor
\State $R\gets\emptyset$
\ForAll{$r\in Q$, decodes first, then EDF} \Comment{assign}
  \State $G\gets$ narrowest unreserved group with $\hat f_r(t;G)\le d_r$
  \State \textbf{if} $G$ exists \textbf{then} $R[r]\gets G$
\EndFor
\ForAll{ready $(r,G)\in R$ in EDF order} \Comment{lend and dispatch}
  \State Lend unreserved idle GPUs to $G$ to minimize $\hat f_r(t;G)$
  \State $F\gets F\setminus G$, \quad $Q\gets Q\setminus\{r\}$
  \State Dispatch $E(r,G,k)$ \Comment{encode first if $k=\mathrm{denoise}_1$}
\EndFor
\end{algorithmic}
\end{algorithm}

\subsubsection{Scheduling Algorithm}
\label{sec:design:control:algorithm}
Whenever a request arrives or a non-encode event finishes, \sys runs one scheduling pass (\cref{alg:sched}).
The pass first reclaims the GPUs of finished events and requeues their requests (lines~1--3), then sheds requests that can no longer meet their deadlines (lines~4--5).
It next visits the remaining requests in priority order and reserves a group for each (lines~6--9).
Finally, it lends unreserved idle GPUs to the reserved groups that are ready and dispatches their events (lines~10--13).
Four rules guide these steps.
\paragraph{Choosing the narrowest group.}
Since denoising speeds up sublinearly with width, the scheduler saves GPUs by giving each request the narrowest group that meets its deadline, testing profiled widths in increasing order.
At each width, it evaluates $\hat f_r(t;G)$ (\cref{eq:finish}) for every unreserved group $G$ and stops at the first width that meets $d_r$.
For a candidate $G$, the scheduler uses profiled durations to estimate how much longer each busy member stays occupied by its running event; the longest such wait gives $q_r(t)$, which is zero if all members are idle.
A new request encodes on the group chosen for its first denoising step, since encoding gains little from extra GPUs beyond splitting reference images.
\paragraph{Width follows slack.}
Because every step is a separate event and regrouping costs only \val{1}--\val{2}~ms (\cref{sec:design:exec:denoise}), a request's width can change between steps at almost no cost.
The scheduler therefore reevaluates the width at every pass: a request that has queued gets a wider group to still meet its deadline, and one that is ahead gets a narrower group and releases GPUs to others.
Idle GPUs are lent to running events and reclaimed when others need them.
\paragraph{Overload control.}
Under overload, a request delayed in the queue may need a wider group to catch up, leaving fewer GPUs for requests behind it. To limit this cascade (\cref{fig:char:serving}d), the scheduler sheds $r$ once it would miss $d_r$ even if started immediately at its fastest width, with no queueing or margin, so only requests already out of time are shed.
\paragraph{Deadline order.}
When requests compete for the same GPUs, decodes choose first because each completes a request, and among the rest, the request with the earliest deadline chooses first (earliest-deadline-first, EDF).
Each pass rebuilds the reservations, so a newly arrived request with an earlier deadline can take priority over one still waiting for its group.
First-come-first-served (FCFS) ignores that deadlines differ across models and resolutions: with eight models at $\rho=1$, it meets \val{79.0}\% of deadlines, against \val{84.8}\% for EDF.
Shortest-job-first (SJF) favors small requests and defers long ones, shedding \val{6} points more of the 2K requests than EDF.

\subsection{\sys: Multi-Node Scaling}
\label{sec:design:multinode}

A catalog can outgrow one node, and so can its load.
\sys scales out with the node as the unit: every node runs the three planes unchanged, and a request never spans nodes, because NVLink does not span nodes.
A model is thus stored once on every node that serves it, and each of those nodes can devote all of its GPUs to that model's burst.
A global scheduler places models on nodes and routes each request to one of them.

\paragraph{Static Placement.}
A node absorbs a model's burst by rebuilding the model's DiT on more of the node's GPUs, so the number of nodes a model needs follows its bursts, not its mean load.
The scheduler measures each model's \emph{burst peak} from a history trace: within each short window, it sums the single-GPU latencies of the model's requests and divides by the window length, which gives the number of GPUs the burst keeps busy.
The burst peak \emph{$b_m$} is this value in the busiest window or at a high quantile of the windows.
Each copy is counted as covering $N$ GPUs of the model's burst peak, since a node can devote all of its $N$ GPUs to one model.

\Cref{alg:place} then places copies in rounds.
The first round gives every model one node, largest DiT first, since large DiTs are the hardest to fit.
Each later round gives one more node to every model whose burst is still uncovered, largest uncovered burst first, until no burst is uncovered or no node can take another copy.
A copy goes only to a node whose catalog, with the new model, still passes the startup check of \cref{sec:design:data:layout}: its fixed part must leave room to rebuild the largest DiT and to run every request class.
Among those nodes, it goes to the one whose fixed part is smallest afterwards.
A node stores a VLM backbone once no matter how many models use it, so a model adds less to a node that already holds its backbone, and models that share a backbone tend to share nodes.
If a burst stays uncovered, the scheduler reports it together with the smallest cluster that covers every burst.
Placement is computed before the nodes start and stays fixed while serving; moving models between nodes as burst peaks shift is future work.

\begin{algorithm}[t]
  \small
  \caption{Static placement by burst peaks.}
  \label{alg:place}
  \begin{algorithmic}[1]
    \Require models $M$ with burst peaks $b_m$, in GPUs
    \Require $K$ nodes of $N$ GPUs each
    \State $C_k \gets \emptyset$ for every node $k$; \ $u_m \gets b_m$ for every model $m$
    \For{$m \in M$, largest DiT first} \Comment{first round}
      \State \Call{Place}{$m$}
    \EndFor
    \Repeat \Comment{later rounds}
      \For{$m \in M$ with $u_m > 0$, largest $u_m$ first}
        \State \Call{Place}{$m$}
      \EndFor
    \Until{no copy was placed in the round}
    \Procedure{Place}{$m$}
      \State $F \gets \{k : m \notin C_k \text{ and } C_k \cup \{m\} \text{ passes the startup check}\}$
      \If{$F \neq \emptyset$}
        \State $k^\ast \gets \arg\min_{k \in F}$ fixed part of $C_k \cup \{m\}$
        \State $C_{k^\ast} \gets C_{k^\ast} \cup \{m\}$; \ $u_m \gets u_m - N$
      \EndIf
    \EndProcedure
  \end{algorithmic}
\end{algorithm}

\paragraph{Routing.}
When a request arrives, the router sends it to the node with the least outstanding work among the nodes that hold its model.
The router tracks each node's outstanding work itself, as the sum of the single-GPU latencies $S_r$ of the requests it has sent to the node and not yet received back, so the nodes need no new interface.
Ties go to the node with fewer outstanding requests.
Thus, when a model held by only one node bursts, that node's outstanding work grows, and requests for its other models shift to their copies elsewhere.

\section{Implementation}
\label{sec:impl}

\paragraph{Codebase.}
\sys comprises about \val{17K} lines of Python on PyTorch~\cite{pytorch}, plus a \val{1K}-line Triton~\cite{triton} communicator.
Each model family uses released Diffusers~\cite{diffusers} classes and checkpoints with about \val{400} lines of adapters for stepwise denoising and Ulysses attention~\cite{ulysses}.
One event loop runs the scheduler and memory manager behind an OpenAI-compatible API gateway and drives one worker process per GPU.
Workers map each other's weights regions with CUDA IPC, so the transfer engine copies peer slices directly between GPUs; per-block forward pre-hooks overlap transfer with execution. The communicator implements NCCL's Simple and LL protocols~\cite{nccl,demystify-nccl}.\looseness=-1

\paragraph{Correctness.}
Single-GPU images match the reference pipelines bit for bit. At each width, denoising outputs are bit-identical with our communicator and with NCCL, and with resident and streamed weights. Strip-parallel decoding matches a one-GPU decode at \val{56}~dB PSNR (\cref{sec:design:exec:decode}).

\paragraph{Use of AI.}
The authors made the observations in \cref{sec:char}, designed \sys and its components (\cref{sec:design}), and wrote the framework. Claude Code helped implement model adapters and optimize communicator kernels.

\setcounter{topnumber}{3}
\section{Experiments}
\label{sec:eval}

\subsection{Experimental Setup}
\label{sec:eval:setup}

\paragraph{Testbed and models.}
Unless stated otherwise, experiments run on one node with 8$\times$H100 SXM GPUs (80~GiB each) linked over NVLink and NVSwitch, plus 112 CPU cores and 1~TB of host memory. \sys runs on PyTorch~2.13 and CUDA~12.9.
The catalog has four generation and four editing models (\cref{tab:workload-models}): Qwen-Image, Qwen-Image-Edit, and Qwen-Image-Edit-2511 (38.1~GiB DiTs), HunyuanImage-2.1 (32.5~GiB), LongCat-Image and LongCat-Image-Edit (11.7~GiB), and Kandinsky 5.0 T2I Lite and I2I Lite (12.4~GiB). All eight share the Qwen2.5-VL-7B encoder~\cite{qwen25vl} and run eight denoising steps without classifier-free guidance.
We also evaluate catalogs of up to ten models and catalogs with several VLM backbones in \cref{sec:eval:catalog}; \cref{app:workload} lists every catalog and request configuration.

\begin{table}[t]
  \centering
  \footnotesize\setlength{\tabcolsep}{0pt}\renewcommand{\arraystretch}{0.95}
  \begin{tabular*}{\columnwidth}{@{\extracolsep{\fill}}lccccccc@{}}
    \toprule
    \multirow{2}{*}{Model} & \multirow{2}{*}{Task} & DiT & $S$ & \multirow{2}{*}{\mix{uniform}} & \multicolumn{3}{c}{\mix{skew-}} \\
    \cmidrule(l){6-8}
    & & (GiB) & (s) & & \mix{large} & \mix{small} & \mix{edit} \\
    \midrule
    Qwen-Image           & T2I & 38.1 & 2.19 & 12.5 & \textbf{57.8} & 4.2 & 12.8 \\
    Qwen-Image-Edit-2511 & I2I & 38.1 & 5.64 & 12.5 & 12.8 & 12.8 & \textbf{57.8} \\
    Qwen-Image-Edit      & I2I & 38.1 & 4.24 & 12.5 & 12.6 & 12.6 & 12.6 \\
    HunyuanImage-2.1     & T2I & 32.5 & 3.13 & 12.5 & 2.8 & 2.8 & 2.8 \\
    LongCat-Image        & T2I & 11.7 & 1.04 & 12.5 & 4.2 & \textbf{57.8} & 4.2 \\
    LongCat-Image-Edit   & I2I & 11.7 & 2.19 & 12.5 & 5.5 & 5.5 & 5.5 \\
    Kandinsky-5 T2I Lite & T2I & 12.4 & 1.69 & 12.5 & 2.2 & 2.2 & 2.2 \\
    Kandinsky-5 I2I Lite & I2I & 12.4 & 1.85 & 12.5 & 2.2 & 2.2 & 2.2 \\
    \midrule
    \multicolumn{4}{@{}l}{Mean single-GPU latency $\mathbb{E}[S]$ (s)} & 2.75 & 2.85 & 2.23 & 4.40 \\
    \multicolumn{4}{@{}l}{Request rate at $\rho=1$ (req/s)} & 2.91 & 2.81 & 3.58 & 1.82 \\
    \bottomrule
  \end{tabular*}
  \caption{The eight-model catalog on Qwen2.5-VL-7B and each model's share of requests (\%) in the four mixes. T2I: text-to-image; I2I: image editing. DiT: weights. $S$: mean single-GPU latency. Rate at $\rho=1$: $8/\mathbb{E}[S]$ on eight GPUs.}
  \label{tab:workload-models}
\end{table}

\paragraph{Workloads and metric.}
We evaluate four mixes of model popularity. The \mix{uniform} mix gives each model 12.5\% of requests. The other three follow request shares of the eight most active tenants in a production image-generation trace~\cite{katz,alibaba-t2i-trace} and give the largest share (57.8\%) to Qwen-Image (\mix{skew-large}), LongCat-Image (\mix{skew-small}), or Qwen-Image-Edit-2511 (\mix{skew-edit}); \cref{tab:workload-models} gives every model's share in each mix.
We sample output resolutions and reference-image counts from \cref{fig:workload} and spread each configuration uniformly over the models that support it.
The mixes differ in work per request, so we compare them at the same normalized offered load $\rho = \lambda\cdot\mathbb{E}[S]/N$, where $\lambda$ is the arrival rate, $N$ is the number of GPUs, and $S$ is a request's end-to-end latency on one GPU with its weights resident, averaged over the mix.
At $\rho=1$, arrivals bring $N$ GPU-seconds of single-GPU work per second; for \mix{skew-large}, $\mathbb{E}[S]=\val{2.85}$~s, so $\rho=1$ is \val{2.81}~req/s.
At each load, we generate a Poisson trace and derive bursty variants by changing only arrival times, keeping the requests and the mean rate but targeting per-model interarrival coefficients of variation (CVs) of 2, 3, and 4 (Poisson: 1).
All systems replay the same trace per setting; we measure for 3--10~min after a 1-min warm-up.
Unless otherwise stated, each request has a latency SLO of $1.2S$, and we report SLO attainment over all arrivals in the measurement window; shed and late requests count as misses.

\begin{figure*}[t]
  \centering
  \includegraphics[width=\textwidth]{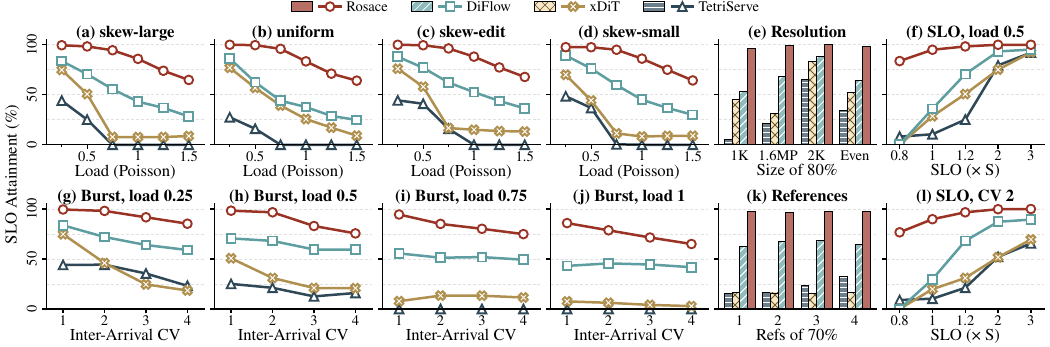}
    \caption{End-to-end SLO attainment.
      (a)--(d)~Poisson, loads 0.25--1.5, one mix each.
      (g)--(j)~\mix{skew-large}, one load each, CV 1 (Poisson) to 4.
      (e)~Load 0.75, output sizes mixed 8:1:1, each dominant in turn (Even: 1:1:1).
      (k)~\mix{skew-edit}, load 0.75, Qwen-Image-Edit-2511's reference counts mixed 7:1:1:1.
      (f)(l)~SLO $0.8S$--$3S$, \mix{skew-large}, load 0.5, Poisson (f) and CV~2 (l).
    }
  \label{fig:eval:e2e}
\end{figure*}

\paragraph{Baselines.}
Each baseline stands for one class of design and keeps its own scaling and admission policies. We port all three into \sys's engine following their released code, so every system runs the same workers, pinned host weights, and execution profiles, and differences come from system design alone.
\textbf{xDiT}~\cite{xdit} stands for replica serving: each model runs on fixed GPUs at a fixed SP width; we use width~1, which gave it the highest attainment in our tests, and add a Ray Serve-like autoscaler that re-proportions replicas to each model's demand over the last \val{10}~s, loading new ones from host memory.
\textbf{TetriServe}~\cite{tetriserve} stands for deadline-aware step-level scheduling: it assigns 1, 2, 4, or 8 GPUs to each denoising step and never sheds; we extend it to a catalog by loading the requested model's pipeline from host memory onto GPUs that lack it.
\textbf{DiFlow}~\cite{diflow} is a multi-model diffusion serving system with the idea of micro-serving: it serves pipelines as components shared across models in its own way, loads missing ones from host memory, runs each stage and step on one GPU, and rejects arrivals when the work in flight exceeds their slack.
\Cref{sec:eval:planes} strengthens these designs one mechanism at a time: whole models copied between GPUs over NVLink, parallel host loading, a static layout, and TetriServe on \sys's planes with \sys's overload control.

\subsection{Main Comparison with Baselines}
\label{sec:eval:e2e}

We compare \sys with the three baselines while varying one aspect of the workload at a time: load, model popularity, burstiness, request content, and deadline tightness (\cref{fig:eval:e2e}).

\paragraph{Load.}
\sys leads every baseline on every mix at every load (\cref{fig:eval:e2e}a--d).
At full load ($\rho=1$), it meets \val{83.4}--\val{88.1}\% of deadlines, \val{35.5}--\val{45.7} points above DiFlow, the strongest baseline, which reaches that level only at $\rho=0.25$; \cref{app:permodel} breaks the comparison down by model.
Two observations explain most of the gap.
First, \sys moves weights more often than any baseline, at a fraction of the cost per move. At $\rho=0.5$, it rebuilds a DiT \val{1.9}--\val{2.9} times per request. These transfers are in flight for only \val{2.5}--\val{5.1}\% of its GPU time. TetriServe loads a pipeline from host memory \val{1.0}--\val{1.7} times per request and spends \val{13}--\val{25}\% of its GPU time loading; DiFlow loads only \val{0.27}--\val{0.45} times, yet \val{18}--\val{32}\% of its requests finish late. \Cref{sec:eval:planes} isolates the data plane.
Second, xDiT and TetriServe never shed, so backlogs delay later requests: by $\rho=1$, TetriServe meets no deadlines and xDiT \val{7.6}--\val{25.7}\%.
The rest is scheduling: on \sys's planes and overload control, TetriServe's scheduler trails by \val{17.7} points at $\rho=1$.

\paragraph{Model popularity.}
\sys is the least sensitive to which model is popular:
at $\rho = 0.75$,
its attainment varies by only \val{1.8} points across the four mixes, against \val{18.2} for DiFlow and \val{31.4} for xDiT, and it leads DiFlow by \val{34.1}--\val{51.9} points (\cref{fig:eval:e2e}a--d).
Since every model keeps a slice on every GPU, \sys can rebuild the popular model on any GPU, whereas each baseline relies on a mix that suits its loading policy.
DiFlow fares better on skewed mixes (\val{55.6}--\val{62.2}\% against \val{44.0}\% on \mix{uniform}), where the popular model stays on the GPUs and loads drop from \val{0.50} to \val{0.32}--\val{0.35} per request.
xDiT is the reverse: its layout of one replica per model fits \mix{uniform} (\val{39.2}\%), but on a skewed mix the popular model outgrows its replica and new replicas loaded from host memory arrive too late: that model's requests meet \val{0}--\val{4.3}\%, and xDiT overall \val{7.8}--\val{16.7}\%.

\paragraph{Bursty arrivals.}
On \mix{skew-large}, we vary burstiness (interarrival CV 1--4) while holding requests and mean load fixed. At CV~2--4, \sys leads DiFlow by \val{16.2}--\val{33.8} points at every load (\cref{fig:eval:e2e}g--j).
At $\rho=0.75$, raising CV to~4 lowers \sys's attainment from \val{94.5}\% to \val{74.9}\%, mainly through shedding infeasible requests. At most \val{0.7}\% of arrivals finish late at any load and CV.
DiFlow sheds \val{5.0}--\val{14.7} points more and still finishes \val{10.0}--\val{21.6}\% of requests late.
Bursts hurt even at $\rho=0.25$, where a burst needs many replicas of the popular model at once: xDiT falls from \val{74.8}\% to \val{18.5}\% while it loads them from host memory, whereas \sys regroups GPUs at the next event boundary and meets \val{85.3}\%.

\paragraph{Request content.}
\sys is also insensitive to request content: it meets \val{96.6}--\val{100}\% across output-size mixes and \val{96.8}--\val{97.7}\% across reference counts, leading DiFlow by \val{11.4}--\val{43.3} and \val{28.5}--\val{35.4} points (\cref{fig:eval:e2e}e,k).
The baselines recover as requests grow: from 1K to 2K outputs, DiFlow rises from \val{53.3}\% to \val{88.6}\% and TetriServe from \val{5.1}\% to \val{65.7}\%; from one to four reference images, TetriServe rises from \val{15.4}\% to \val{32.4}\%.
A longer request has more absolute slack to absorb a host load, which the deadline sweep below isolates.
DiFlow and xDiT stay flat in the reference sweep (\val{62.3}--\val{69.0}\% and \val{15.3}--\val{16.9}\%), bound by the skew to edit models.

\paragraph{Deadline tightness.}
This sweep varies only the SLO latency, from $0.8S$ to $3S$ on the same requests (\cref{fig:eval:e2e}f,l): the tighter the deadline, the larger \sys's lead.
At $0.8S$, a request must run faster than one GPU can: DiFlow and xDiT, at one GPU per pass, meet no deadlines, TetriServe's step-level SP meets \val{8.1}\%, and \sys \val{83.7}\%.
At $S$, no slack remains for queueing or host loading: \sys meets \val{95.0}\% and DiFlow \val{35.9}\%, a \val{59.1}-point lead.
With more slack, DiFlow's late requests fall from \val{58.1}\% at $S$ to none at $2S$, but its early abort still rejects arrivals whose slack is shorter than the work in flight: \val{4.8}\% of requests even at $3S$ and \val{10.6}\% at CV~2, where \sys meets every deadline.

\begin{figure}[t]
  \centering
  \includegraphics{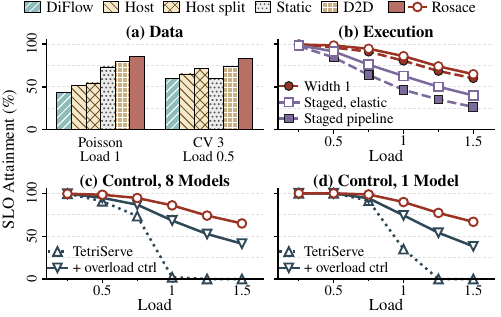}
  \caption{One plane replaced at a time (SLO $1.2S$; (a)--(c) \mix{skew-large}): (a)~Data, (b)~Execution, (c)(d)~Control.}
  \label{fig:eval:planes}
\end{figure}

\subsection{Ablation Studies of \sys}
\label{sec:eval:planes}
\label{sec:eval:ablation}

\paragraph{Replacing one plane at a time.}
\label{sec:eval:planes:replace}
We replace one plane of \sys at a time with an alternative design and keep the other two, measuring what each plane contributes to SLO attainment on the \mix{skew-large} mix at loads $\rho$ from 0.25 to 1.5; each panel of \cref{fig:eval:planes} varies one plane.

\textit{Data plane.}
We compare four alternative weight-placement and loading strategies  (\cref{fig:eval:planes}a). We also include DiFlow as a reference baseline.
\emph{Host} loads a model's pipeline from pinned host memory; \emph{Host split} has each GPU of a group load $1/n$ of it and all-gather the rest, adapting Prism's parallel loading~\cite{prism}; \emph{Static} keeps every model resident in the best fixed layout we tested for this mix; \emph{D2D} keeps each model whole on one GPU and copies it to other GPUs over NVLink, as BlitzScale~\cite{blitzscale} does for LLM replicas.
Under Poisson arrivals at $\rho=1$, host loading costs \sys \val{31.2}--\val{34.6} points and leaves it only \val{8.2}--\val{11.6} points above DiFlow.
Static trails by \val{12.6} points and falls below Host at CV~3, where its fixed layout cannot add replicas for a burst.
D2D comes closest, \val{6.1} points behind (\val{8.7} at CV~3), and loses on the large models, which it cannot expand:
at CV~3, it sheds \val{34.3}\% of Qwen-Image requests against \val{21.8}\% for \sys.
A whole DiT fills its GPU, so the popular model can spread only to empty GPUs, whereas slices leave every GPU room for a rebuild.

\textit{Execution plane.}
We compare three alternatives (\cref{fig:eval:planes}b). The \emph{staged pipeline} dedicates GPU~0 to encoding and GPU~7 to decoding and denoises each request on one of GPUs~1--6; \emph{Staged, elastic} lets it denoise on several of the six; \emph{Width~1} uses \sys's stage placement but runs each step on one GPU.
At $\rho=1$, they meet \val{46.5}\%, \val{62.7}\%, and \val{80.5}\% of deadlines.
Freeing stages from fixed GPUs is thus worth \val{23.2}--\val{34.0} points: pinned stages leave the encoding and decoding GPUs idle while denoising queues on the other six.
Elastic width adds \val{5.4} points on top (\val{16.2} when stages are pinned), since a request that has waited can speed up its remaining steps; \cref{tab:ctrl-ablation} breaks down how the control plane uses it.

\textit{Control plane.}
We run TetriServe's scheduler on \sys's data and execution planes (\cref{fig:eval:planes}c,d).
The planes alone lift it from \val{25.1}\% to \val{90.7}\% at $\rho=0.5$.
At $\rho=1$, it collapses to \val{2.1}\% without shedding and reaches \val{68.2}\% with \sys's overload control, still \val{17.7} points below \sys.
The gap is not about weight placement: with a single model, where nothing is ever loaded, it is \val{15.5}--\val{28.6} points at $\rho \ge 1$. TetriServe replans in rounds of several steps, a coarse grain for few-step requests.

\textit{Overheads.}
Under load, a GPU gathers the \val{32.9}~GiB of Qwen-Image DiT weights it lacks in \val{145}--\val{148}~ms at the median; since the transfer overlaps with denoising, the first step takes only \val{8.2}--\val{14.3}~ms longer, and the peers supplying the slices slow down by \val{0.7}--\val{1.0}\%. The median scheduling decision takes \val{0.59}--\val{1.37}~ms, and control overhead totals \val{9.9}--\val{15.7}~ms per request, \val{0.5}--\val{0.7}\% of end-to-end latency.

\paragraph{Control-plane mechanisms.}
\label{sec:eval:planes:control}
\begin{table}[t]
  \centering
  \footnotesize\setlength{\tabcolsep}{0pt}\setlength{\aboverulesep}{1pt}\setlength{\belowrulesep}{1pt}\renewcommand{\arraystretch}{0.95}
  \begin{tabular*}{\columnwidth}{@{\extracolsep{\fill}}lccccccccc@{}}
    \toprule
    & \multicolumn{3}{c}{EDF, width 1} & \multicolumn{3}{c}{+ Step-level SP} & \multicolumn{3}{c}{+ Lending} \\
    \cmidrule(lr){2-4}\cmidrule(lr){5-7}\cmidrule(l){8-10}
    Shed & off & on & $\times$ & off & on & $\times$ & off & on & $\times$ \\
    \midrule
    Base Config & 81.6 & 90.1 & 0.97 & 92.5 & 93.7 & 0.94 & 94.9 & \textbf{95.9} & \textbf{1.20} \\
    Tight SLO   & 33.5 & 37.9 & 1.02 & 74.7 & 86.5 & 1.06 & 81.7 & \textbf{86.7} & \textbf{1.35} \\
    Heavy Load  & 11.6 & 79.2 & 0.97 & 1.1  & 82.4 & 0.93 & 0.4  & \textbf{83.4} & \textbf{1.01} \\
    Bursty Load & 69.1 & 88.2 & 0.97 & 69.8 & 90.3 & 0.95 & 74.3 & \textbf{92.1} & \textbf{1.29} \\
    \bottomrule
  \end{tabular*}
  \caption{Control-plane ablation on the \mix{uniform} mix. Off/on: attainment (\%) without/with shedding; $\times$: speedup of served requests. Base Config: Poisson, $\rho{=}0.75$, SLO $1.2S$; Tight SLO: $S$; Heavy Load: $\rho{=}1$; Bursty Load: $\rho{=}0.5$, CV~3.}
  \label{tab:ctrl-ablation}
\end{table}

We then build \sys's scheduler up one mechanism at a time on the \mix{uniform} mix (\cref{tab:ctrl-ablation}): EDF at width~1, then step-level SP, then lending, which gives \sys's scheduler, each with and without overload control.
Besides Base Config, we tighten the SLO, raise the load, and make arrivals bursty, to show where each mechanism matters.

\textit{Step-level SP.}
Step-level SP matters most when deadlines are tight.
Choosing the width at every step recovers time lost to queueing.
With shedding on, it adds \val{3.6} points over width~1 in Base Config and \val{48.6} under Tight SLO (\val{37.9}\% to \val{86.5}\%), where one GPU leaves no slack for queueing.

\textit{Overload control.}
Overload control matters most under Heavy Load and Bursty Load. 
Without shedding, step-level SP does worse than EDF under Heavy Load: a wider step uses more GPU time because speedup is sublinear (\cref{sec:char:serving}), and with no idle GPU that time delays every request behind it.
Once shedding bounds the backlog, SP meets 82.4\% against EDF's 79.2\%, and lending adds one more point. Under Bursty Load, shedding raises SP with lending from 74.3\% to 92.1\%.

\textit{GPU lending.}
Lending shortens latency beyond the narrowest width that meets each deadline. With shedding on, it raises the speedup of served requests from $1.06\times$ to $1.35\times$ under Tight SLO with attainment nearly unchanged, and from $0.95\times$ to $1.29\times$ under Bursty Load, where attainment also rises from \val{90.3}\% to \val{92.1}\%.

\begin{figure}[t]
  \centering
  \includegraphics[width=\columnwidth]{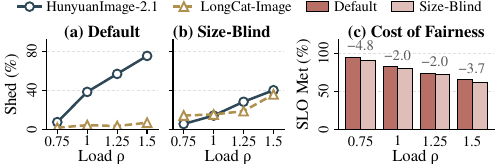}
  \caption{Fairness under overload (\mix{uniform} mix, Poisson, SLO $1.2S$). (a), (b)~Share of requests shed for the most and least shed models under largest-first shedding (default) and size-blind admission. (c)~SLO attainment lost from (a) to (b).}
  \label{fig:eval:fair}
\end{figure}

\textit{Fairness under overload.}
\label{sec:eval:fair}
On the \mix{uniform} mix, \sys keeps completing more requests in time as the load grows past saturation: \val{2.47}, \val{2.61}, and \val{2.84} requests per second at $\rho=1$, 1.25, and 1.5.
Shedding falls mostly on the requests that need the most GPU-seconds to meet their deadlines, so it is uneven across models (\cref{fig:eval:fair}a): at $\rho=1$, per-model shed rates span \val{34} points.
For platforms that must treat all requests alike, \sys offers a size-blind admission gate, which rejects an arrival when the node's admitted, unfinished requests reach the number of GPUs, whatever the request's size.
The gate narrows the span at $\rho=1$ from \val{34} to \val{10} points for \val{2.0} points of overall attainment; at $\rho=1.5$, the gap between HunyuanImage-2.1 and LongCat-Image, the most and least shed models under largest-first shedding, falls from \val{68} to \val{4} points (\cref{fig:eval:fair}b), at a cost of \val{2.0}--\val{4.8} points of overall attainment across loads (\cref{fig:eval:fair}c).

\subsection{Sensitivity and Scalability of \sys}
\label{sec:eval:catalog}
\suppressfloats[t]
\begin{figure}[t]
  \centering
  \includegraphics{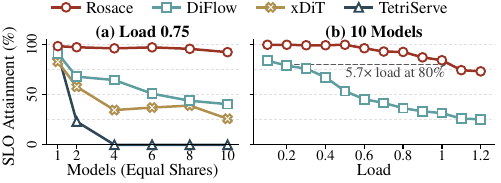}
  \caption{Catalog size (equal shares, Poisson, SLO $1.2S$). (a)~1 to 10 models at load 0.75; points past a 0\% point are drawn at 0. (b)~10 models at load 0.1--1.2.}
  \label{fig:eval:catalog}
\end{figure}

\paragraph{Number of models.}
\sys's lead grows with the catalog: at load 0.75, it meets \val{92.6}--\val{98.6}\% from one to ten models (adding Qwen-Image-Edit-2509 with 38.1~GiB DiT and LongCat-Image-Dev with 11.7~GiB DiT on Qwen2.5-VL-7B), while DiFlow falls from \val{91.1}\% to \val{40.6}\%, xDiT from \val{83.0}\% to \val{26.0}\%, and TetriServe meets none from four models on (\cref{fig:eval:catalog}a).
The lead over the strongest baseline widens from \val{7.2} to \val{52.0} points, since each added model costs \sys one more slice per GPU but costs the baselines more loads from host memory.
With ten models, \sys leads DiFlow by up to \val{56.2} points (at $\rho=0.8$) and holds \val{80}\% attainment up to $\rho=\val{1.05}$, \val{5.7}$\times$ the load at which DiFlow does (\cref{fig:eval:catalog}b).
A catalog fits if it passes the check in \cref{sec:design:data:layout}; \cref{tab:app:catalogs} lists the models of each catalog.

\begin{figure}[t]
  \centering
  \includegraphics[width=\columnwidth]{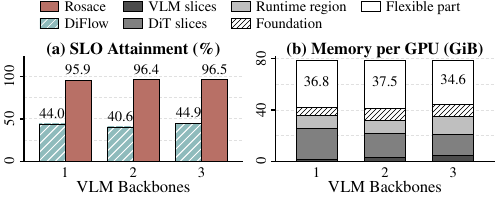}
  \caption{One, two, and three VLM backbones (\mix{uniform} mix, load 0.75, Poisson, SLO $1.2S$): (a)~SLO attainment; (b)~\sys's memory per GPU.}
  \label{fig:eval:backbone}
\end{figure}

\paragraph{VLM backbones.}
\sys does not depend on a single shared VLM.
At the same load, we add backbones by substituting Qwen-Image-2.1 (\val{13.3}~GiB DiT) and JoyAI-Image-Edit-Plus (\val{30.3}~GiB) on Qwen3-VL-8B for Qwen-Image and Qwen-Image-Edit (\val{38.1}~GiB each), then Krea-2-Raw (\val{24.5}~GiB, Qwen3-VL-4B, $1024^2$) for HunyuanImage-2.1 (\val{32.5}~GiB, $2048^2$).
Each backbone is stored once as slices: VLM slices grow from \val{1.7} to \val{4.4}~GiB per GPU, and the smaller DiTs keep the flexible part at \val{34.6}--\val{37.5}~GiB (\cref{fig:eval:backbone}b).
\sys meets \val{95.9}--\val{96.5}\% in all three catalogs and leads DiFlow by \val{51.6}--\val{55.8} points (\cref{fig:eval:backbone}a).

\begin{figure}[t]
  \centering
  \includegraphics{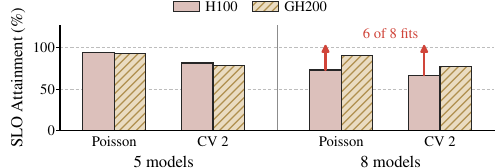}
  \caption{One 4$\times$H100 node (80~GiB per GPU) against one 4$\times$GH200 node (96~GiB per GPU) at load 0.5, with catalogs of five and eight models under Poisson and CV~2 arrivals. With eight models, the H100 node holds only six.}
  \label{fig:eval:hardware}
\end{figure}

\paragraph{Hardware.}
\sys is not tied to one GPU model, and more memory per GPU lets a node hold a larger catalog.
We compare a node of 4$\times$H100 (80~GiB per GPU) with a node of 4$\times$GH200 (96~GiB per GPU) at load 0.5 (\cref{fig:eval:hardware}).
With five models, both nodes hold the catalog and are within \val{3} points of each other; with eight, the H100 node holds only six and fails every request for the other two, so the GH200 node leads by \val{10.8}--\val{17.8} points under Poisson and CV~2 arrivals.

\begin{figure}[t]
  \centering
  \includegraphics[width=\columnwidth]{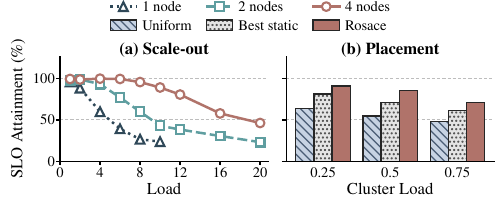}
  \caption{\sys on up to four 4$\times$GH200 nodes.
  (a)~The same traces on one, two, and four nodes, each serving the eight-model catalog; load is the offered single-GPU work in GPUs, so load 4 is $\rho=1$ for one node.
  (b)~Four nodes, 15 models, CV~2 arrivals: \sys's placement against two static layouts of whole models.}
  \label{fig:multinode}
\end{figure}

\paragraph{Multiple nodes.}
\label{sec:eval:multinode}
\sys scales out under the global scheduler of \cref{sec:design:multinode}; we run it on up to four of these GH200 nodes (\cref{fig:multinode}).
Here, load is the offered single-GPU work in GPUs, so load 4 saturates one node ($\rho=1$).
With the eight-model catalog on every node, adding nodes turns overload into headroom: a trace of load 4 is met \val{60.0}\% on one node, \val{93.3}\% on two, and \val{99.9}\% on four, and at load 8, one, two, and four nodes meet \val{26.6}\%, \val{59.9}\%, and \val{95.8}\% (\cref{fig:multinode}a).
A larger cluster also does better at the same load per GPU, since bursts spread over more GPUs: at $\rho=0.5$, one, two, and four nodes meet \val{88.5}\%, \val{93.3}\%, and \val{95.8}\%; at $\rho=1$, no node has spare GPUs for other nodes' bursts, and all three meet \val{57.9}--\val{60.0}\%.

The multi-backbone catalog of 15 models (\cref{tab:app:catalogs}) fits on no single node: its DiTs alone take \val{362}~GiB of the \val{384}~GiB of GPU memory in a node, leaving no room to rebuild a DiT.
We serve it on four nodes and compare placement by burst peaks (\cref{alg:place}) with two static layouts of whole models on fixed GPUs, like \emph{Static} in \cref{fig:eval:planes}a: \emph{Uniform}, with equal replicas per model, and \emph{Best static}, the best such layout chosen with the future load known in advance.
Under CV~2 arrivals, \sys meets \val{90.9}\%, \val{85.4}\%, and \val{71.1}\% of deadlines at cluster loads 0.25, 0.5, and 0.75, \val{9.5}--\val{14.1} points above Best static and \val{23.4}--\val{30.6} above Uniform (\cref{fig:multinode}b).

\section{Related Work and Discussion}
\label{sec:discussion}

\paragraph{Diffusion serving.}
xDiT~\cite{xdit}, vLLM~\cite{vllm}, and SGLang~\cite{sglang} serve a single diffusion pipeline in a fixed configuration across GPUs. Recent systems such as TetriServe~\cite{tetriserve}, GF-DiT~\cite{gfdit}, GenServe~\cite{genserve}, and DDiT~\cite{ddit} adapt SP at step granularity, but serve only one or two models, resident on every GPU.
DiFlow and ServerlessT2I independently scale the components of each pipeline~\cite{diflow,serverlesst2i}, but fetching missing weights from host memory still exceeds a few-step request's slack.
\sys extends step-level width selection to an entire catalog: it keeps weights resident as slices across GPUs and rebuilds the requested DiT on the selected GPUs over NVLink.

\paragraph{Multi-model LLM serving.}
Multi-LLM serving systems share GPUs by multiplexing or autoscaling~\cite{muxserve,prism,serverlessllm,aegaeon,blitzscale,janus}.
MuxServe~\cite{muxserve} colocates models on a GPU and re-divides the KV cache among them, and Prism~\cite{prism} balloons GPU memory, colocating low-demand models and evicting idle ones to host memory.
Aegaeon~\cite{aegaeon} switches models at token granularity, loading weights from a host-memory cache; BlitzScale~\cite{blitzscale} multicasts parameters from running instances to spare GPUs and serves layer by layer before loading ends.
\sys instead targets diffusion: its data plane serves bursts with replicas rebuilt from slices over NVLink, since batching helps little; its execution plane runs the three asymmetric stages of a diffusion pipeline as separate events; and its control plane schedules compute-bound requests that hold no KV cache and take predictable time.

\paragraph{Stage-disaggregated serving.}
LLM serving systems like Splitwise~\cite{splitwise} and DistServe~\cite{distserve} split a request into prefill and decode stages that run on different GPUs.
Multimodal LLM systems further separate image encoding from the two~\cite{epd,qiu2025modserve,elasticmm,hydrainfer} and scale or re-assign each stage's instances as load shifts~\cite{epd,qiu2025modserve,elasticmm}.
For diffusion, TridentServe~\cite{tridentserve} places replicas of the encode, diffuse, and decode stages on GPUs under a placement plan that it re-derives when the stages' throughputs diverge, and DisagFusion~\cite{disagfusion} runs the stages as separate services and rebalances their instance ratio.
\sys shares their premise that stages differ in cost, but binds no GPU to a stage: every stage of every model in the catalog runs as events on whichever GPUs are idle, and each denoising step chooses its own width.

\paragraph{Reusable state and caching.}
LLM serving is organized around the KV cache: systems compress it for storage and transfer~\cite{cachegen}, schedule requests around a shared cache pool~\cite{mooncake}, and keep the entries that a workflow will reuse next~\cite{kvflow, pan2026scalesim}.
Diffusion requests carry little such state: Qwen-Image-2.1~\cite{qwenimage21} reuses the keys and values of its prompt and reference-image tokens across the denoising steps of a request through block-causal attention, but rebuilds them for every request.
Across requests, ElasticMM~\cite{elasticmm} caches the encoded tokens of repeated image inputs, NIRVANA~\cite{nirvana} resumes from the intermediate noise of a similar earlier prompt, MoDM~\cite{modm} refines a cached image with a smaller model, and FlashPS~\cite{flashps} reuses cached activations for the unmasked regions of an edit.
Such step skipping approximates the image and saves part of a 50-step run; NIRVANA notes that its applicability becomes limited once models need few steps, and feature caching loses more quality on step-distilled models~\cite{disca}.
\sys targets few-step models instead: distillation removes far more steps, with minimal impact on quality~\cite{dmd,dmd2}.

\paragraph{Faster and smaller models.}
Beyond step distillation~\cite{dmd,dmd2}, sparse attention~\cite{ditfastattn,vsa,radialattention,fpsattention,pocoattn}, token compression~\cite{hilotoken}, and regional execution~\cite{flashdiff} shorten a denoising step, and quantization~\cite{svdquant} also shrinks the weights, by 3.5$\times$ for the 12B FLUX.1 at 4 bits.
These techniques are orthogonal to \sys and sharpen its premise: a faster request leaves even less slack for loading weights on demand.
Smaller weights make whole replicas easier to place, and equally let a \sys node hold a larger catalog.
We leave the support of these techniques to future work.
\section{Conclusion}
\label{sec:conclusion}

We presented \sys, which serves a catalog of few-step diffusion models on a multi-GPU node where no GPU holds the whole catalog and host loading exceeds the SLO slack.
\sys follows the \emph{store once, run anywhere} principle through (1)~a data plane that keeps the catalog resident as per-GPU slices and rebuilds any DiT from peer slices within one denoising step; (2)~an execution plane that runs each stage and step on any group of GPUs; and (3)~a control plane that gives each request the fewest GPUs that meet its deadline at every event boundary.
On an 8$\times$H100 node serving ten models, \sys improves SLO attainment by up to \val{56.2} points over DiFlow and sustains \val{5.7}$\times$ its load at \val{80}\% attainment.

\section*{Acknowledgments}

This work was supported in part through computational resources provided by the Rosen Center for Advanced Computing (RCAC) at Purdue University.
This work also used Anvil AI at Purdue University~\cite{song2022anvil} and DeltaAI at NCSA~\cite{bode2025deltaai} through allocation CIS261702 from the Advanced Cyberinfrastructure Coordination Ecosystem: Services \& Support (ACCESS) program~\cite{boerner2023access}, which is supported by U.S. National Science Foundation grants \#2138259, \#2138286, \#2138307, \#2137603, and \#2138296.

{\small
\bibliographystyle{unsrt}
\bibliography{bib/references}}

\appendix
\raggedend
\newpage
\section*{Appendix}
\Cref{app:workload,app:profiles,app:permodel} give the workload details, the request profiles that the scheduler plans from, and the SLO attainment of each model on the \mix{uniform} mix.

\section{Workload Details}
\label{app:workload}

\Cref{tab:app:workload} lists the request configurations of the eight models; \cref{tab:workload-models} gives their shares of requests in the four mixes.
\Cref{tab:app:catalogs} lists the models in each catalog of the scaling experiments (\cref{sec:eval:catalog}), where every model receives the same share of requests; column MN marks the multi-node catalog.

\begin{table}[H]
  \centering\footnotesize\setlength{\tabcolsep}{3pt}\renewcommand{\arraystretch}{0.95}
  \begin{tabular*}{\columnwidth}{@{\extracolsep{\fill}}lcccc@{}}
    \toprule
    Model & Task & Output size & Refs & $S$ (s) \\
    \midrule
    Qwen-Image & T2I & $1024^2$, $1328^2$ & --- & 1.67--2.86 \\
    Qwen-Image-Edit-2511 & I2I & $1024^2$ & 1--7 & 3.66--24.47 \\
    Qwen-Image-Edit & I2I & $1024^2$ & 1 & 4.24 \\
    HunyuanImage-2.1 & T2I & $2048^2$ & --- & 3.13 \\
    LongCat-Image & T2I & $1024^2$ & --- & 1.04 \\
    LongCat-Image-Edit & I2I & $1024^2$ & 1 & 2.19 \\
    Kandinsky-5 T2I Lite & T2I & $1024^2$ & --- & 1.69 \\
    Kandinsky-5 I2I Lite & I2I & $1024^2$ & 1 & 1.85 \\
    \bottomrule
  \end{tabular*}
  \caption{Request configurations of the eight-model catalog. Refs: reference images per request. $S$: single-GPU end-to-end latency, a range where the configurations differ. In the Poisson traces replayed at $\rho=1$, Qwen-Image serves 57\% of its requests at $1024^2$ and 43\% at $1328^2$, and 71\% of Qwen-Image-Edit-2511's carry one reference image.}
  \label{tab:app:workload}
\end{table}

\begin{table}[H]
  \centering\footnotesize\setlength{\tabcolsep}{1.9pt}\renewcommand{\arraystretch}{0.95}
  \begin{tabular*}{\columnwidth}{@{\extracolsep{\fill}}lc *{10}{>{\centering\arraybackslash}p{1.0em}}@{}}
    \toprule
    \multirow{2}{*}{Model} & DiT & \multicolumn{6}{c}{Number of models} & \multicolumn{3}{c}{Backbones} & \multicolumn{1}{c@{}}{\multirow{2}{*}{MN}} \\
    \cmidrule{3-8}\cmidrule{9-11}
    & (GiB) & 1 & 2 & 4 & 6 & 8 & 10 & 1 & 2 & 3 & \\
    \midrule
    \multicolumn{12}{@{}l}{\emph{On Qwen2.5-VL-7B}} \\
    \hspace{0.5em}Qwen-Image & 38.1 & $\bullet$ & $\bullet$ & $\bullet$ & $\bullet$ & $\bullet$ & $\bullet$ & $\bullet$ &  & & $\bullet$ \\
    \hspace{0.5em}Qwen-Image-Edit-2511 & 38.1 &  & $\bullet$ & $\bullet$ & $\bullet$ & $\bullet$ & $\bullet$ & $\bullet$ & $\bullet$ & $\bullet$ & $\bullet$ \\
    \hspace{0.5em}Qwen-Image-Edit & 38.1 &  &  & $\bullet$ & $\bullet$ & $\bullet$ & $\bullet$ & $\bullet$ &  & & $\bullet$ \\
    \hspace{0.5em}HunyuanImage-2.1 & 32.5 &  &  &  & $\bullet$ & $\bullet$ & $\bullet$ & $\bullet$ & $\bullet$ & & $\bullet$ \\
    \hspace{0.5em}LongCat-Image & 11.7 &  &  &  & $\bullet$ & $\bullet$ & $\bullet$ & $\bullet$ & $\bullet$ & $\bullet$ & $\bullet$ \\
    \hspace{0.5em}LongCat-Image-Edit & 11.7 &  &  & $\bullet$ & $\bullet$ & $\bullet$ & $\bullet$ & $\bullet$ & $\bullet$ & $\bullet$ & $\bullet$ \\
    \hspace{0.5em}Kandinsky-5 T2I Lite & 12.4 &  &  &  &  & $\bullet$ & $\bullet$ & $\bullet$ & $\bullet$ & $\bullet$ & $\bullet$ \\
    \hspace{0.5em}Kandinsky-5 I2I Lite & 12.4 &  &  &  &  & $\bullet$ & $\bullet$ & $\bullet$ & $\bullet$ & $\bullet$ & $\bullet$ \\
    \hspace{0.5em}Qwen-Image-Edit-2509 & 38.1 &  &  &  &  &  & $\bullet$ &  &  & & $\bullet$ \\
    \hspace{0.5em}LongCat-Image-Dev & 11.7 &  &  &  &  &  & $\bullet$ &  &  & & $\bullet$ \\
    \hspace{0.5em}Qwen-Image-2512 & 38.1 &  &  &  &  &  &  &  &  &  & $\bullet$ \\
    \hspace{0.5em}LongCat-Image-Edit-Turbo & 11.7 &  &  &  &  &  &  &  &  &  & $\bullet$ \\
    \addlinespace[3pt]
    \multicolumn{12}{@{}l}{\emph{On Qwen3-VL-8B}} \\
    \hspace{0.5em}Qwen-Image-2.1 & 13.3 &  &  &  &  &  &  &  & $\bullet$ & $\bullet$ & $\bullet$ \\
    \hspace{0.5em}JoyAI-Image-Edit-Plus & 30.3 &  &  &  &  &  &  &  & $\bullet$ & $\bullet$ & $\bullet$ \\
    \addlinespace[3pt]
    \multicolumn{12}{@{}l}{\emph{On Qwen3-VL-4B}} \\
    \hspace{0.5em}Krea-2-Raw & 24.5 &  &  &  &  &  &  &  &  & $\bullet$ & $\bullet$ \\
    \bottomrule
  \end{tabular*}
  \caption{Catalogs of the scaling experiments; a dot marks a model that a catalog serves. MN: the multi-node catalog (\cref{sec:eval:multinode}), whose DiTs total \val{362}~GiB.}
  \label{tab:app:catalogs}
\end{table}

\newpage
\section{Request Profiles}
\label{app:profiles}

\Cref{tab:app:speedup} lists the time of a denoising step on one GPU for the profiled request configurations and its speedup with the SP width.
Each configuration is measured with its model served alone, one request at a time, over 50 requests.

\begin{table}[H]
  \centering\footnotesize\setlength{\tabcolsep}{3pt}\renewcommand{\arraystretch}{0.95}
  \begin{tabular*}{\columnwidth}{@{\extracolsep{\fill}}lccc rccc@{}}
    \toprule
    \multirow{2}{*}{Model} & \multirow{2}{*}{Res.} & \multirow{2}{*}{Refs} & \multirow{2}{*}{$k_{\max}$} & Step & \multicolumn{3}{c}{Speedup on} \\
    \cmidrule{6-8}
    & & & & (ms) & 2 & 4 & $k_{\max}$ \\
    \midrule
    \multirow{2}{*}{Qwen-Image} & $1024^2$ & 0 & 8 & 182 & 1.61 & 2.37 & 2.28 \\
     & $1328^2$ & 0 & 8 & 322 & 1.72 & 2.88 & 4.02 \\
    \midrule
    \multirow{3}{*}{Qwen-Image-Edit-2511} & $1024^2$ & 1 & 8 & 414 & 1.68 & 2.85 & 4.46 \\
     & $1024^2$ & 3 & 8 & 1011 & 1.77 & 3.19 & 5.42 \\
     & $1024^2$ & 5 & 8 & 1791 & 1.79 & 3.17 & 5.51 \\
    \midrule
    Qwen-Image-Edit & $1024^2$ & 1 & 8 & 457 & 1.57 & 2.48 & 3.32 \\
    HunyuanImage-2.1 & $2048^2$ & 0 & 7 & 333 & 1.81 & 3.14 & 4.41 \\
    LongCat-Image & $1024^2$ & 0 & 8 & 96 & 1.55 & 2.35 & 3.09 \\
    LongCat-Image-Edit & $1024^2$ & 1 & 8 & 212 & 1.60 & 2.61 & 3.88 \\
    Kandinsky-5 T2I Lite & $1024^2$ & 0 & 5 & 183 & 1.80 & 2.83 & 2.74 \\
    Kandinsky-5 I2I Lite & $1024^2$ & 1 & 5 & 184 & 1.80 & 2.88 & 2.77 \\
    \midrule
    \multirow{2}{*}{Qwen-Image-2.1} & $1024^2$ & 0 & 8 & 148 & 1.83 & 3.36 & 5.27 \\
     & $2048^2$ & 0 & 8 & 783 & 1.89 & 3.73 & 7.10 \\
    \midrule
    \multirow{3}{*}{JoyAI-Image-Edit-Plus} & $1024^2$ & 1 & 8 & 534 & 1.89 & 3.54 & 6.22 \\
     & $1024^2$ & 2 & 8 & 946 & 1.90 & 3.66 & 6.87 \\
     & $1024^2$ & 3 & 8 & 1447 & 1.90 & 3.67 & 7.16 \\
    \bottomrule
  \end{tabular*}
  \caption{Speedup of a denoising step with the SP width. Step: median time on one GPU. $k_{\max}$: the widest group the model supports on the eight-GPU node.}
  \label{tab:app:speedup}
\end{table}

\section{SLO Attainment per Model}
\label{app:permodel}

\Cref{tab:app:permodel} breaks the comparison with DiFlow on the \mix{uniform} mix (\cref{sec:eval:e2e}) down by model, at loads 0.75 and 1.

\begin{table}[H]
  \centering\footnotesize\setlength{\tabcolsep}{3pt}\renewcommand{\arraystretch}{0.95}
  \begin{tabular*}{\columnwidth}{@{\extracolsep{\fill}}lcccc@{}}
    \toprule
    \multirow{2}{*}{Model} & \multicolumn{2}{c}{$\rho=0.75$} & \multicolumn{2}{c}{$\rho=1$} \\
    \cmidrule{2-3}\cmidrule{4-5}
    & \sys & DiFlow & \sys & DiFlow \\
    \midrule
    Qwen-Image & 92.6 & 26.0 & 87.0 & 22.7 \\
    Qwen-Image-Edit-2511 & 97.9 & 38.8 & 69.9 & 36.4 \\
    Qwen-Image-Edit & 88.9 & 69.4 & 81.2 & 50.0 \\
    HunyuanImage-2.1 & 92.2 & 36.7 & 61.3 & 24.6 \\
    LongCat-Image & 97.9 & 32.7 & 93.8 & 18.2 \\
    LongCat-Image-Edit & 98.1 & 71.4 & 92.3 & 68.2 \\
    Kandinsky-5 T2I Lite & 100.0 & 42.9 & 88.2 & 35.4 \\
    Kandinsky-5 I2I Lite & 96.6 & 34.7 & 92.2 & 46.2 \\
    \bottomrule
  \end{tabular*}
  \caption{SLO attainment per model (\%) of \sys and DiFlow, the strongest baseline at these loads, on the \mix{uniform} mix (Poisson, SLO $1.2S$), one run each, with \mbox{47--58} requests per model at $\rho=0.75$ and \mbox{62--73} at $\rho=1$.}
  \label{tab:app:permodel}
\end{table}

\end{document}